\documentclass[11pt,a4paper]{article}
\usepackage[T1]{fontenc}
\usepackage{lmodern}
\usepackage{indentfirst}
\usepackage{amsmath,amssymb,amsthm,mathtools}
\usepackage[margin=27mm]{geometry}
\usepackage{microtype,enumitem,xcolor}
\usepackage[colorlinks=true,linkcolor=blue!45!black,citecolor=blue!45!black,urlcolor=blue!45!black]{hyperref}
\usepackage{cleveref}
\makeatletter
\@ifpackagelater{cleveref}{2010/09/16}{}{%
  \def\cref@thmoptarg[#1]#2#3#4{%
    \crefalias{#3}{#1}%
    \cref@thmnoarg{#2}{#3}{#4}}}
\makeatother
\hypersetup{pdftitle={Exact minimum distances of two families of narrow-sense BCH codes},pdfauthor={Ya-Fang Feng and Weiwei Yang}}
\setlist[enumerate]{itemsep=3pt,topsep=5pt}
\numberwithin{equation}{section}
\newtheorem{theorem}{Theorem}[section]
\newtheorem{lemma}[theorem]{Lemma}

\newtheorem{corollary}[theorem]{Corollary}
\newtheorem{conjecture}[theorem]{Conjecture}
\crefname{conjecture}{Conjecture}{Conjectures}
\crefname{table}{Table}{Tables}
\theoremstyle{definition}

\makeatletter
\g@addto@macro\th@remark{\thm@headfont{\bfseries}}
\makeatother
\let\amsthmproof\proof
\newcommand{\boldproof}[1][\proofname]{\amsthmproof[\normalfont\bfseries #1]}
\let\proof\boldproof
\theoremstyle{remark}
\newtheorem{remark}[theorem]{Remark}
\renewcommand{\pmod}[1]{\nobreak\,(\mathrm{mod}\;#1)}
\newcommand{\F}{\mathbb F}
\newcommand{\Tr}{\operatorname{Tr}}
\newcommand{\rad}{\operatorname{rad}}
\newcommand{\rank}{\operatorname{rank}}
\newcommand{\wt}{\operatorname{wt}}
\newcommand{\db}{d_{\mathrm B}}
\newcommand{\doi}[1]{\href{https://doi.org/#1}{doi: #1}}
\title{Exact minimum distances of two families\\of narrow-sense BCH codes}
\author{%
Ya-Fang Feng and Weiwei Yang\thanks{Corresponding author.}\\[0.5em]
\small Communications Engineering College, Army Engineering University of PLA\\
\small Nanjing 210007, China\\
\small E-mail: \texttt{yafangf@126.com}; \texttt{wwyang1981@163.com}}
\date{}

\begin{document}
\maketitle
\vspace{-1.5em}

\begin{abstract}
Determining the exact minimum distance of a BCH code remains
an important and challenging problem in coding theory. Let
$C_{(q,n,\delta,b)}$ denote the BCH code over $\F_q$ with length $n$,
designed distance $\delta$ and starting exponent $b$. The code is called \emph{primitive} if $n=q^s-1$ for some positive
integer $s$, and it is called \emph{narrow-sense} if $b=1$.
The \emph{Bose distance} of a narrow-sense BCH code is defined
as the largest designed distance for which the code remains
unchanged. More precisely, we have
\[
 \db\bigl(C_{(q,n,\delta,1)}\bigr)
 =\max\bigl\{D\in\mathbb Z:\delta\leq D\leq n,\;
   C_{(q,n,D,1)}=C_{(q,n,\delta,1)}\bigr\}.
\]
For every prime power $q$ and all integers $m$ and $t$ with
$1\leq t\leq m-2$, Ding, Du, and Zhou~\cite{DDZ} showed that
the Bose distance of the primitive narrow-sense BCH code
$C_{(q,q^m-1,q^t+1,1)}$ is given by
\[
 \db\bigl(C_{(q,q^m-1,q^t+1,1)}\bigr)
 =\left\lfloor\frac{q^m-2}{q^{m-t}-1}\right\rfloor+1.
\]
They further conjectured that its minimum distance equals
its Bose distance. Motivated by this
conjecture, we use quadratic and Hermitian forms over finite fields
to determine the exact minimum distances of two families of
narrow-sense BCH codes that include both primitive and nonprimitive
codes. As corollaries, we establish the conjecture for two infinite
families of parameters. Specifically, let $Q=q^r$, where $r$ is a
positive integer. For $(m,t)=(5r,3r)$, we prove that
$C_{(q,Q^5-1,Q^3+1,1)}$ has minimum distance $Q^3+Q+1$ whenever
$q$ is a power of $2$. For $(m,t)=(8r,5r)$, we prove that
$C_{(q,Q^8-1,Q^5+1,1)}$ has minimum distance $Q^5+Q^2+1$ for every $q=p^a$, where $p$ is a prime
and $a$ is a positive integer.
In addition, we consider the case $(m,t)=(7r,4r)$, for which
the conjectured minimum distance is $Q^4+Q+1$.
For each fixed power $q$ of $2$, we prove that
\[
 \lim_{r\to\infty}
 \frac{d\bigl(C_{(q,Q^7-1,Q^4+1,1)}\bigr)}
      {Q^4+Q+1}=1.
\]
We also use Hermitian forms of odd rank to construct a family of
nonprimitive BCH codes $C_{(q,n,\delta,1)}$ whose minimum distance
and Bose distance both equal $\delta+Q+1$.
\end{abstract}

\section{Introduction}\label{sec:intro}

\subsection{Introduction of basic concepts}\label{sec:intro-basics}

Let $\F_q$ be the finite field of order $q$, where $q$ is a prime
power, and put $\F_q^*=\F_q\setminus\{0\}$. A code of length $n$ over $\F_q$ is a
nonempty subset $C$ of $\F_q^n$. Its elements are called codewords.
We call $C$ a \emph{linear code} if it is an $\F_q$-subspace of $\F_q^n$.
For a codeword $\mathbf c=(c_0,\ldots,c_{n-1})\in C$, its support
and Hamming weight are defined, respectively, by
\[
 \operatorname{supp}(\mathbf c)=\{i\in\{0,\ldots,n-1\}:c_i\ne0\},
 \qquad \wt(\mathbf c)=|\operatorname{supp}(\mathbf c)|.
\]
For a nonzero linear code $C$, the Hamming distance between
two codewords $\mathbf c,\mathbf d\in C$ is defined as
$\wt(\mathbf c-\mathbf d)$, and the minimum distance of $C$
is given by
\[
 d(C)=\min_{\substack{\mathbf c,\mathbf d\in C\\
                      \mathbf c\ne\mathbf d}}
       \wt(\mathbf c-\mathbf d)
     =\min_{\mathbf c\in C\setminus\{\mathbf 0\}}\wt(\mathbf c).
\]
If $C$ has dimension $k$ and minimum distance $d$, its parameters
are denoted by $[n,k,d]_q$, and its rate is defined as $k/n$.

Let $C$ be a linear code of length $n$ over $\F_q$.
We call $C$ a \emph{cyclic code} if
$(c_{n-1},c_0,\ldots,c_{n-2})\in C$ whenever
$(c_0,\ldots,c_{n-1})\in C$.
We identify each vector $\mathbf c=(c_0,\ldots,c_{n-1})\in\F_q^n$
with the polynomial $c(x)=\sum_{i=0}^{n-1}c_ix^i$ in the ring
$\F_q[x]/\langle x^n-1\rangle$. Under this identification, the cyclic
shift of $\mathbf c$ corresponds to $xc(x)$.
Every cyclic code $C$ is a principal ideal in this ring. There is a
unique monic divisor $g(x)$ of $x^n-1$ such that $C=\langle g(x)\rangle$.
The polynomial $g(x)$ is called the \emph{generator polynomial} of $C$,
and $\dim C=n-\deg g(x)$. For further details, see~\cite{HuffmanPless}.
For an integer $n\geq2$ with $\gcd(n,q)=1$, let
$\ell=\operatorname{ord}_n(q)$ denote the multiplicative order
of $q$ modulo $n$ and fix a primitive $n$th root of unity
$\beta\in\F_{q^\ell}$. Write $\mathbb Z_n=\{0,1,\ldots,n-1\}$
and denote the least nonnegative residue of $a$ modulo $n$ by $a\bmod n$.
For $i\in\mathbb Z$, the $q$-cyclotomic coset of $i$ modulo $n$ and the
minimal polynomial of $\beta^i$ over $\F_q$ are given by
\[
 C_i=\{iq^j\bmod n:0\leq j<\ell_i\},\qquad
 M_i(x)=\prod_{j\in C_i}(x-\beta^j),
\]
where $\ell_i$ is the least positive integer for which
$iq^{\ell_i}\equiv i\pmod n$. The distinct $q$-cyclotomic cosets modulo $n$ form a partition
of $\mathbb Z_n$ and are in one-to-one correspondence with the
monic irreducible factors of $x^n-1$ over $\F_q$ via the map
$C_i\mapsto M_i(x)$ (see~\cite[Sections 1, 4, and 5]{DingLi}).

Let $C$ be a cyclic code of length $n$ over $\F_q$ and $b,\delta$
integers with $2\leq\delta\leq n$. We call $C$ a
\emph{BCH code} with designed distance $\delta$ and starting exponent
$b$ if its generator polynomial is
\begin{equation}\label{eq:code-definition}
 g_{q,n,\delta,b}(x)
 =\operatorname{lcm}\bigl(M_b(x),M_{b+1}(x),\ldots,M_{b+\delta-2}(x)\bigr),
\end{equation}
where $\operatorname{lcm}(\cdot)$ denotes the monic least common multiple.
We write
\[
 C=C_{(q,n,\delta,b)}=\langle g_{q,n,\delta,b}(x)\rangle
 \subseteq\F_q[x]/\langle x^n-1\rangle .
\]
The BCH code is called \emph{narrow-sense} if $b=1$ and \emph{primitive}
if $n=q^s-1$ for some positive integer $s$.
BCH codes were introduced independently by Hocquenghem~\cite{Hocquenghem}
and by Bose and Ray-Chaudhuri~\cite{Bose}.

The defining set of a cyclic code $\langle g(x)\rangle$ with respect
to $\beta$ is $\{j\in\mathbb Z_n:g(\beta^j)=0\}$. By
\eqref{eq:code-definition}, the defining set of $C_{(q,n,\delta,b)}$ is
\[
 T(b,\delta)=\bigcup_{j=b}^{b+\delta-2}C_j,\qquad
 g_{q,n,\delta,b}(x)=\prod_{j\in T(b,\delta)}(x-\beta^j).
\]
Since $M_j(x)$
is the minimal polynomial of $\beta^j$ over $\F_q$, we have
\[
 \mathbf c\in C_{(q,n,\delta,b)}
 \quad\Longleftrightarrow\quad g_{q,n,\delta,b}(x)\mid c(x)
 \quad\Longleftrightarrow\quad c(\beta^b)=\cdots=c(\beta^{b+\delta-2})=0.
\]

Let $C$ and $C'$ be cyclic codes of length $n$ over $\F_q$ with
defining sets $T$ and $T'$, respectively, relative to $\beta$.
If $T\subseteq T'$, every codeword of $C'$ has a polynomial
representative that vanishes at $\beta^j$ for every $j\in T$,
so $C'$ is a subcode of $C$, which we write as $C'\subseteq C$.
In particular, if $T=T'$, then $C=C'$.

\subsection{The motivations of this paper
}\label{sec:intro-motivation}

BCH codes have been a hot research topic for two main reasons.
First, BCH codes are widely
used in communication and data storage systems. For example, the
DVB-S2 satellite broadcasting standard~\cite[Sections~5.3.1--5.3.2]{ETSIDVBS2}
and the DVB-T2 terrestrial broadcasting standard~\cite[Section~6.1]{ETSIDVBT2}
both use an outer BCH code to correct residual errors after the inner
low-density parity-check code is decoded. For multilevel-cell NAND
flash memories, Cho et al.~\cite{ChoEtAl2014} proposed block-wise
concatenated BCH codes to correct errors in the stored data.
Second, BCH codes are closely related to several areas of mathematics,
including algebra, algebraic number theory, algebraic function fields,
algebraic geometry, combinatorics, elementary number theory, finite fields,
graph theory, and group theory~\cite{CCDL}.

Despite decades of progress in the study of BCH codes, exact minimum
distances are known for relatively few families~\cite{DingLi,CCDL}.
A classical result in coding theory, known as the BCH bound,
states that the minimum distance of a nonzero BCH code
$C_{(q,n,\delta,b)}$ is at least its designed distance $\delta$
(see~\cite[Theorem~2.1]{DingLi}).
For a narrow-sense BCH code with $2\leq\delta<n$, increasing the
designed distance from $\delta$ to $\delta+1$ adds just one exponent,
$\delta$, to the list $1,\ldots,\delta-1$. Thus
\[
 T(1,\delta+1)=T(1,\delta)\cup C_\delta.
\]
If $\delta\in T(1,\delta)$, then its entire $q$-cyclotomic coset
$C_\delta$ is already contained in $T(1,\delta)$. In this case the
two defining sets coincide and the code remains unchanged, i.e.,
$C_{(q,n,\delta+1,1)}=C_{(q,n,\delta,1)}$.
The \emph{Bose distance} of a narrow-sense BCH code is the largest
designed distance that defines that code
(see~\cite[Ch.~7, \S~6, p.~205]{MacWilliamsSloane}).
Equivalently, we have
\[
 \db\bigl(C_{(q,n,\delta,1)}\bigr)
 =\max\bigl\{D\in\mathbb Z:\delta\leq D\leq n,\;
       C_{(q,n,D,1)}=C_{(q,n,\delta,1)}\bigr\}.
\]
It is easy to see that
\begin{equation}\label{eq:three-distances}
 d\bigl(C_{(q,n,\delta,1)}\bigr)\geq
 \db\bigl(C_{(q,n,\delta,1)}\bigr)\geq\delta .
\end{equation}

Ding, Du, and Zhou~\cite[Lemma~12]{DDZ} studied primitive
narrow-sense BCH codes of length $q^m-1$ and designed distance
$q^t+1$, where $q$ is a prime power and $m,t$ are integers with
$1\leq t\leq m-2$. They proved that
\begin{equation}\label{eq:bose-formula}
 \db\bigl(C_{(q,q^m-1,q^t+1,1)}\bigr)
 =\left\lfloor\frac{q^m-2}{q^{m-t}-1}\right\rfloor+1 .
\end{equation}
They also proposed the following conjecture~\cite[Conjecture~2]{DDZ}.

\begin{conjecture}\label{conj:ddz}
For every prime power $q$ and all integers $1\leq t\leq m-2$, we have
\[
 d\bigl(C_{(q,q^m-1,q^t+1,1)}\bigr)
 =\db\bigl(C_{(q,q^m-1,q^t+1,1)}\bigr)
 =\left\lfloor\frac{q^m-2}{q^{m-t}-1}\right\rfloor+1 .
\]
\end{conjecture}

Ding, Du, and Zhou proved several cases of \cref{conj:ddz} in their
original paper. Subsequent work has established the conjecture for
additional families of BCH codes. In the cases below where $d=q^t+1$,
the equality $d=\db$ follows from \eqref{eq:three-distances}.
\begin{enumerate}[label={$(\mathrm{\roman*})$}]
\item Ding, Du, and Zhou~\cite[Theorem~13]{DDZ} proved that, for
$m\geq4$, $d=\db=(q^m-1)/(q^{m-t}-1)$ when $m-t\mid t$, and
$d=\db=q^t+1$ when $2t\mid m$.
\item Shany and Berman~\cite[Theorem~1]{ShanyBerman} proved that
$d=\db=(2^m-(-1)^m)/3$ when $q=2$, $t=m-2$, and $m\geq4$.
Fang, Dai, and Hu~\cite{Fang} verified the same distance by an
idempotent search for odd $m$ with $5\leq m\leq15$ and gave proofs
for $m\in\{5,7,9\}$.
\item Chen, Chen, Ding, and Lao~\cite[Theorem~6]{CCDL} proved that
$d=\db=q^t+1$ when $pt\mid m$, where $p$ is the characteristic of
$\F_q$. They later proved the same result for every proper divisor $t$
of $m$~\cite[Theorem~8]{CCDLGoppa}.
\item Zheng~\cite[Theorem~9]{ZhengGoodZeroSets} proved that
$d=\db=q^t+1$ when either $t=2r$ and $5r\mid m$, or $t=3r$ and
$8r\mid m$, where $r$ is a positive integer.
\end{enumerate}
\vspace{-0.6\baselineskip}
Despite this progress, \cref{conj:ddz} remains open in general.\par
\vspace{0.6\baselineskip}

\subsection{The contributions of this paper}\label{sec:intro-results}

Let $q$ be a prime power, $r$ a positive integer, and $Q=q^r$.
For each narrow-sense BCH code $C_{(q,n,D,1)}$ in the following
two families, we prove that the minimum distance and the Bose
distance both equal the designed distance $D$.

First, when $q$ is a power of $2$, let $c,k,m$ be integers with
$c\geq0$, $k\geq2$, and $m\geq2(c+k)$.
For every positive divisor $\lambda$ of $Q-1$, define
\[
 n=\frac{Q^m-1}{\lambda},\qquad
 D=\frac{Q^{m-c-1}-1}{Q-1}-Q^{m-c-k-1}.
\]
For this family, we choose a quadratic form on $\F_{Q^m}$ whose
polar form has rank $2(c+k)$ over $\F_Q$ and rank $2k$ when
restricted to an $(m-c)$-dimensional $\F_Q$-subspace $U$.
We then choose $b\in\F_{Q^m}$ so that adding
$\bigl(\Tr_{\F_{Q^m}/\F_Q}(bx)\bigr)^2$ to the quadratic form
yields exactly $D$ projective zeros on $U$ without changing
the polar form.

Second, for any prime power $q$, let $\rho\geq3$ be an odd integer,
$c$ a nonnegative integer, and $\ell$ an integer with $\ell\geq2c+\rho$.
For every positive divisor $\lambda$ of $Q^2-1$, define
\[
 n=\frac{Q^{2\ell}-1}{\lambda},\qquad
 D=\frac{Q^{2\ell-2c-1}-Q^{2\ell-2c-\rho}
                  +Q^{2\ell-2c-\rho-1}-1}{Q^2-1}.
\]
For this family, we choose a Hermitian form $H$ on $\F_{Q^{2\ell}}$
that has rank $2c+\rho$ over $\F_{Q^2}$ and rank $\rho$ when
restricted to an $(\ell-c)$-dimensional $\F_{Q^2}$-subspace $U$.
Since $\rho$ is odd, the restriction of $H$ to $U$ has exactly
$D$ projective zeros.

In the polynomial representing the quadratic form, each mixed
term $x^{Q^u+Q^v}$ with $u<v$ satisfies $v-u\geq c+k$.
For $H(x,x)$, the corresponding bound is $v-u\geq2c+\rho$.
Combining these bounds with an analysis of cyclic carries in
base $Q$, we verify the required power-sum identities and obtain
a codeword of weight $D$ from the projective zeros.

As corollaries, we establish \Cref{conj:ddz} for $(m,t)=(5r,3r)$
when $q$ is a power of $2$, and for $(m,t)=(8r,5r)$ for every
prime power $q$. For $(m,t)=(7r,4r)$, we prove that $d/\db\to1$
as $r\to\infty$ for each fixed power $q$ of $2$.
\Cref{tab:intro-ddz} summarizes these results.
\begin{table}[htbp]
\centering
\setlength{\abovecaptionskip}{3pt}
\caption{Distances of $C_{(q,q^m-1,q^t+1,1)}$ for $Q=q^r$.}
\label{tab:intro-ddz}
\small
\setlength{\tabcolsep}{4pt}
\begin{tabular*}{\linewidth}{@{\extracolsep{\fill}}llllr@{}}
\hline
$(m,t)$ & $q$ & Bose distance $\db$ & Minimum distance $d$ & Result\\
\hline
$(5r,3r)$ & power of $2$ & $Q^3+Q+1$
 & $d=\db$ & \Cref{cor:53}\\
$(8r,5r)$ & any prime power & $Q^5+Q^2+1$
 & $d=\db$ & \Cref{cor:85}\\
$(7r,4r)$ & power of $2$ & $Q^4+Q+1$
 & $\db\leq d\leq\db+Q^2$ & \Cref{cor:74}\\
\hline
\end{tabular*}
\par\smallskip
\raggedright
\noindent
Note that in the first two rows of \Cref{tab:intro-ddz},
the minimum distance equals the Bose distance and strictly
exceeds the designed distance.
\end{table}

For the second family, let $c=0$, $\ell\geq4$, $\lambda=Q^2-1$,
and $N=(Q^{2\ell}-1)/(Q^2-1)$.
With $D$ as in \Cref{thm:hermitian-sections} and
$\Delta=D-Q-1$, \Cref{thm:hermitian-design} gives
\[
 C_{(q,N,\Delta,1)}=C_{(q,N,D,1)},\qquad
 d(C_{(q,N,\Delta,1)})=\db(C_{(q,N,\Delta,1)})=D.
\]
Thus, for every fixed $q$, the gap $D-\Delta=Q+1$ is
unbounded as $r$ increases. The same theorem gives bounds
on the minimum distance of the primitive narrow-sense BCH
code of length $Q^{2\ell}-1$ and designed distance
$Q^{2\ell-3}+1$ when $\rho=3$.

\section{Preliminaries}\label{sec:prelim}

\subsection{Lemmas on BCH codes}\label{sec:cyclic-prelim}

\begin{lemma}\label{lem:bch}
\textup{\cite[Section~5.1]{HuffmanPless}}
Let $C=C_{(q,n,\delta,b)}$ be a nonzero BCH code with designed
distance $\delta$. Then we have $d(C)\geq\delta$. If $b=1$, then we have
\[
 d(C)\geq\db(C)\geq\delta.
\]
\end{lemma}

\begin{lemma}
\label{lem:frobenius}
For a prime power $q$ and an integer $n\geq2$ with $\gcd(n,q)=1$,
let $C_i$ denote the $q$-cyclotomic coset of $i$ modulo $n$.
Fix an integer $r\geq1$ and put $Q=q^r$. Then we have
\[
 C_{Qj}=C_j\qquad(j\in\mathbb Z_n).
\]
If $T$ is the defining set of a cyclic code of length $n$ over
$\F_q$, then we have
\[
 \{Qj\bmod n:j\in T\}=T.
\]
Let $2\leq\delta\leq D\leq n$, and write
\[
 T(1,\delta)=\bigcup_{i=1}^{\delta-1}C_i,
 \qquad T(1,D)=\bigcup_{i=1}^{D-1}C_i.
\]
Suppose that for each integer $j$ with $\delta\leq j<D$ there
exist integers $a_j\geq0$ and $1\leq u_j<\delta$ such that
\[
 Q^{a_j}j\equiv u_j\pmod n.
\]
Then we have $T(1,\delta)=T(1,D)$, and consequently
\[
 C_{(q,n,\delta,1)}=C_{(q,n,D,1)},
 \qquad \db\bigl(C_{(q,n,\delta,1)}\bigr)\geq D.
\]
\end{lemma}
\begin{proof}
By~\cite[Theorem~4.4.2]{HuffmanPless}, the defining set $T$ is a union
of $q$-cyclotomic cosets. Since multiplication by $Q=q^r$ permutes
each such coset, it preserves $T$.
For $\delta\leq j<D$, the assumed congruence gives
$C_j=C_{u_j}\subseteq T(1,\delta)$. Thus $T(1,D)=T(1,\delta)$,
and the common code has Bose distance at least $D$.
\end{proof}

\begin{lemma}\label{lem:support}
\textup{\cite[Ch.~7, \S~6, Eq.~(18)]{MacWilliamsSloane}}
Let $q$ be a prime power, $n$ an integer with $\gcd(n,q)=1$,
$N$ a positive divisor of $n$, and $D$ an integer with $2\leq D\leq n$.
Fix a finite extension $K$ of $\F_q$
containing the primitive $n$th root of unity $\beta$ used to
define the BCH code. Put
\[
 \mu_n=\langle\beta\rangle,\qquad
 \mu_N=\{x\in K^*:x^N=1\}
      =\langle\beta^{n/N}\rangle.
\]
Then we have $\mu_N\subseteq\mu_n\subseteq K^*$ and $|\mu_N|=N$.
Suppose a nonempty set $S\subseteq\mu_N$ satisfies
\begin{equation}\label{eq:moment-checks}
 \sum_{z\in S}z^j=0\qquad(1\leq j<D).
\end{equation}
Then $C_{(q,n,D,1)}$ contains a word of weight $|S|$.
In particular, if $|S|=D$, then by \Cref{lem:bch} we have
$d(C_{(q,n,D,1)})=\db(C_{(q,n,D,1)})=D$. If also
$C_{(q,n,\delta,1)}=C_{(q,n,D,1)}$ for some integer $\delta$ with
$2\leq\delta\leq D$, then we have
\[
 d\bigl(C_{(q,n,\delta,1)}\bigr)=D.
\]
\end{lemma}

\subsection{Trace and projective power sums}

For a prime power $q$ and a positive integer $m$, put
$k=\F_q$ and $K=\F_{q^m}$. The $q$-Frobenius automorphism of $K$
is the map $K\to K$ given by $x\mapsto x^q$. The trace from $K$ to $k$
is the map $\Tr_{K/k}:K\to k$ defined by
\[
 \Tr_{K/k}(x)=\sum_{i=0}^{m-1}x^{q^i}\qquad(x\in K).
\]
The trace pairing on $K$ is the $k$-bilinear form
$(x,y)\mapsto\Tr_{K/k}(xy)$. It is called nondegenerate if the only
element $x\in K$ satisfying $\Tr_{K/k}(xy)=0$ for every $y\in K$ is $x=0$.

For every positive divisor $b$ of $m$, $\F_{q^b}$ is a subfield of $K$,
so we may view $K$ as a vector space over $\F_{q^b}$.
A projective point is a one-dimensional subspace of this vector space.
For $x\in K^*$, the projective point represented by $x$ is the line
\[
 \F_{q^b}x=\{ax:a\in\F_{q^b}\}.
\]
Two vectors $x,y\in K^*$ represent the same projective point
precisely when they span the same line. Equivalently, we have
\[
 \F_{q^b}x=\F_{q^b}y
 \quad\Longleftrightarrow\quad
 y=ax\text{ for some }a\in\F_{q^b}^*.
\]
Thus the set of all representatives of this point is
$x\F_{q^b}^*=\{ax:a\in\F_{q^b}^*\}$. Since $x\ne0$, distinct
scalars give distinct representatives, so this set has $q^b-1$ elements. A subset $\mathcal Z\subseteq K^*$ is invariant under multiplication
by $\F_{q^b}^*$ if
\[
 ax\in\mathcal Z\qquad(a\in\F_{q^b}^*,\ x\in\mathcal Z).
\]
In this case, whenever $\mathcal Z$ contains one representative of a
projective point, it contains all $q^b-1$ representatives of that point.

The indicator function of $\mathcal Z$ on $K^*$ is the function
$\mathbf{1}_{\mathcal Z}:K^*\to\{0,1\}$ defined by
\[
 \mathbf{1}_{\mathcal Z}(x)=
 \begin{cases}
  1,&x\in\mathcal Z,\\
  0,&x\in K^*\setminus\mathcal Z.
 \end{cases}
\]
A polynomial $I(x)\in K[x]$ represents this function if
$I(x)=\mathbf{1}_{\mathcal Z}(x)$ for every $x\in K^*$.
One such polynomial is
\[
 I(x)=\sum_{a\in\mathcal Z}\bigl(1-(x-a)^{q^m-1}\bigr).
\]

\begin{lemma}\label{lem:field}
\textup{\cite[Sections~\textup{\MakeUppercase{\romannumeral 5\relax}.5}
and~\textup{\MakeUppercase{\romannumeral 6\relax}.5}]{Lang}}
With the notation above, the following statements hold.
\begin{enumerate}[label={$(\mathrm{\roman*})$}]
\item The trace $\Tr_{K/k}$ is surjective. It is also $k$-linear, that is,
for all $a,b\in k$ and $x,y\in K$, we have
\[
 \Tr_{K/k}(ax+by)=a\Tr_{K/k}(x)+b\Tr_{K/k}(y).
\]
The trace pairing on $K$ is nondegenerate. For every $k$-linear functional
$\ell:K\to k$, there is a unique $B\in K$ such that
$\ell(x)=\Tr_{K/k}(Bx)$ for all $x\in K$.
\item For every $x\in K$, we have $\Tr_{K/k}(x^q)=\Tr_{K/k}(x)$.
For every intermediate field $k\subseteq E\subseteq K$, we have
\[
 \Tr_{K/k}(x)=\Tr_{E/k}\bigl(\Tr_{K/E}(x)\bigr)\qquad(x\in K).
\]
\item For every positive integer $b$, we have
\[
 \{x\in K:x^{q^b}=x\}=\F_{q^{\gcd(m,b)}}.
\]
In particular, if $b\mid m$, this fixed field is $\F_{q^b}$.
\item For every positive divisor $b$ of $m$, the map $K^*\to K^*$
given by $x\mapsto x^{q^b-1}$ is a group homomorphism with kernel
$\F_{q^b}^*$.
\end{enumerate}
\end{lemma}

Fix a positive divisor $b$ of $m$ and a subset $\mathcal Z\subseteq K^*$
invariant under multiplication by $\F_{q^b}^*$. Put
\[
 e=q^b-1,\qquad N=(q^m-1)/e,\qquad S=\{x^e:x\in\mathcal Z\}.
\]
Let $I(x)=\sum_{i=0}^{s}a_i x^i\in K[x]$ be any polynomial
representing the indicator of $\mathcal Z$ on $K^*$.

\begin{lemma}\label{lem:indicator}
We have
\[
 S\subseteq\{z\in K^*:z^N=1\},\qquad |S|=\frac{|\mathcal Z|}{e}.
\]
For any integer $D\geq2$, if every $i$ with $0\leq i\leq s$
and $a_i\ne0$ satisfies
\begin{equation}\label{eq:exclude-exponent}
 i\not\equiv-ej\pmod{q^m-1}
 \qquad\text{for all }1\leq j<D,
\end{equation}
then we have
\[
 \sum_{z\in S}z^j=0\qquad(1\leq j<D).
\]
\end{lemma}
\begin{proof}
Since $(x^e)^N=x^{eN}=x^{q^m-1}=1$ for every $x\in\mathcal Z$, it follows that
\[
 S=\{x^e:x\in\mathcal Z\}\subseteq\{z\in K^*:z^N=1\}.
\]
By \cref{lem:field}$(\mathrm{\romannumeral 4})$, the map
$x\mapsto x^e$ on $K^*$ has kernel $\F_{q^b}^*$.
For any $z\in S$, choose $x_0\in\mathcal Z$ with $x_0^e=z$.
Then
\[
 \{x\in K^*:x^e=z\}=x_0\F_{q^b}^*\subseteq\mathcal Z,
\]
where the inclusion follows from the assumed invariance of
$\mathcal Z$. Thus each $z\in S$ has exactly $e$ preimages in
$\mathcal Z$, so $|S|=|\mathcal Z|/e$.

By the division algorithm, there exist unique polynomials $H(x),R(x)\in K[x]$
such that
\[
 I(x)=H(x)\bigl(x^{q^m-1}-1\bigr)+R(x),\qquad \deg R<q^m-1.
\]
Since $x^{q^m-1}\equiv1\pmod{x^{q^m-1}-1}$, we have
\[
 R(x)=\sum_{r=0}^{q^m-2}c_r x^r,
\]
where
\[
 c_r=\sum_{\substack{0\leq i\leq s\\i\equiv r\pmod{q^m-1}}}a_i
 \qquad(0\leq r\leq q^m-2).
\]
By the finite-field Fourier inversion formula~\cite[Ch.~7, \S~5,
Lemma~7, Eq.~(16)]{MacWilliamsSloane}, the coefficients of any
polynomial $P(x)=\sum_{u=0}^{q^m-2}d_u x^u\in K[x]$ satisfy
\[
 d_r=\frac{1}{q^m-1}\sum_{x\in K^*}P(x)x^{-r}
 \qquad(0\leq r\leq q^m-2).
\]
For each $a\in K^*$, we have $a^{q^m-1}=1$, so
\[
 I(a)=H(a)\bigl(a^{q^m-1}-1\bigr)+R(a)=R(a).
\]
Applying the inversion formula to $R(x)$ gives
\[
 c_r=\frac{1}{q^m-1}\sum_{x\in K^*}R(x)x^{-r}
    =\frac{1}{q^m-1}\sum_{x\in K^*}I(x)x^{-r}
 \qquad(0\leq r\leq q^m-2).
\]
For $j\in\mathbb Z$, let $r$ be the least nonnegative residue of
$-ej$ modulo $q^m-1$. For every $x\in K^*$, we have $x^{q^m-1}=1$
and hence $x^{-r}=x^{ej}$. Since $I(x)$ represents the indicator of $\mathcal Z$ on $K^*$ and
each $z\in S$ has exactly $e$ preimages in $\mathcal Z$, we obtain
\[
 c_r=\frac{1}{q^m-1}\sum_{x\in K^*}I(x)x^{ej}
 =\frac{1}{q^m-1}\sum_{x\in\mathcal Z}x^{ej}
 =\frac{e}{q^m-1}\sum_{z\in S}z^j.
\]
Since $e=q^b-1$ and $q^m-1$ both equal $-1$ in $K$, we have
$e/(q^m-1)=1$ in $K$. Substituting the expression for $c_r$ yields
\begin{equation}\label{eq:moment-coefficient}
 \sum_{z\in S}z^j
 =\sum_{\substack{0\leq i\leq s\\i\equiv-ej\pmod{q^m-1}}}a_i
 \qquad(j\in\mathbb Z).
\end{equation}
For $1\leq j<D$, condition~\eqref{eq:exclude-exponent} forces every
summand on the right-hand side of \eqref{eq:moment-coefficient} to vanish.
Hence $\sum_{z\in S}z^j=0$.
\end{proof}

For a function $f:K\to k$, the function
$x\mapsto1-f(x)^{q-1}$ is the indicator function of the zero
set $\{x\in K:f(x)=0\}$. That is, the indicator satisfies
\[
 1-f(x)^{q-1}
 =\begin{cases}
  1,&f(x)=0,\\
  0,&f(x)\ne0,
 \end{cases}
 \qquad(x\in K).
\]
This follows because $a^{q-1}=1$ for every $a\in\F_q^*$.
Consequently, for any positive integer $r$ and functions
$f_1,\ldots,f_r:K\to k$, we have
\begin{equation}\label{eq:common-zero-indicator}
 \prod_{i=1}^{r}\bigl(1-f_i(x)^{q-1}\bigr)
 =\begin{cases}
  1,&f_1(x)=\cdots=f_r(x)=0,\\
  0,&\text{otherwise},
 \end{cases}
 \qquad(x\in K).
\end{equation}

\section{Background on quadratic forms and Hermitian forms over finite fields}\label{sec:forms}

For a prime power $q$ and a positive integer $m$, we regard
$V=\F_{q^m}$ as an $m$-dimensional vector space over $\F_q$.
Following the standard definition, a map $f:V\to\F_q$ is a
quadratic form if $f(ax)=a^2f(x)$ for all $a\in\F_q$ and
$x\in V$, and its polar form $B_f:V\times V\to\F_q$, defined by
$$B_f(x,y)=f(x+y)-f(x)-f(y)$$ for $x,y\in V$, is bilinear.
A bilinear form $B:V\times V\to\F_q$ is called alternating if
$B(x,x)=0$ for every $x\in V$.
In characteristic two, the polar form $B_f$ is alternating, since
\[
 B_f(x,x)=f(x+x)-2f(x)=f(0)=0\qquad(x\in V).
\]
For a bilinear form $B$ on $V$, write
$$\rad B=\{x\in V:B(x,y)=0\text{ for all }y\in V\}$$ and
$$\rank B=\dim V-\dim\rad B.$$
We call the form $B$ \emph{nondegenerate} if $\rad B=\{0\}$.

A matrix $A=(a_{ij})\in\F_q^{m\times m}$ is called alternating if
\[
 A^{\mathsf T}=-A,\qquad a_{ii}=0\quad(1\leq i\leq m),
\]
where $A^{\mathsf T}$ denotes the transpose of $A$. With respect to an ordered basis $(v_1,\ldots,v_m)$ of $V$,
the matrix of the bilinear form $B$ is
\[
 A=\bigl(B(v_i,v_j)\bigr)_{1\leq i,j\leq m}.
\]
It is well known that $B$ is alternating if and only if $A$ is alternating.
From \cite[Ch.~8, pp.~68--69]{Taylor}, we know that a finite-dimensional
$\F_q$-space
with a nondegenerate alternating form $B$ has even dimension
$2r$, for some integer $r\geq0$, and admits a \emph{symplectic basis}
$e_1,f_1,\ldots,e_r,f_r$ satisfying
\begin{equation}\label{eq:symplectic-basis}
 \begin{aligned}
  B(e_i,e_j)&=B(f_i,f_j)=0,\\
  B(e_i,f_j)&=-B(f_j,e_i)=\begin{cases}
   1,&i=j,\\
   0,&i\ne j,
  \end{cases}
 \end{aligned}
 \qquad(1\leq i,j\leq r).
\end{equation}
For a subspace $U\subseteq V$, the restricted form
$B_f|_U:U\times U\to\F_q$ is defined by
\[
 (B_f|_U)(x,y)=B_f(x,y)\qquad(x,y\in U).
\]
Its radical and rank are defined by
\[
 \rad(B_f|_U)=\{x\in U:B_f(x,y)=0\text{ for all }y\in U\},\quad
 \rank(B_f|_U)=\dim U-\dim\rad(B_f|_U),
\]
where all dimensions are taken over $\F_q$.

Let $L=\F_{q^2}$ and $W$ be a finite-dimensional $L$-space.
We define conjugation on $L$
to be the map $L\to L$ given by $a\mapsto a^q$. Following the standard definition,
a map $H:W\times W\to L$ is a Hermitian form if
\[
 \begin{aligned}
 H(ax_1+bx_2,y)&=a^qH(x_1,y)+b^qH(x_2,y),\\
 H(x,ay_1+by_2)&=aH(x,y_1)+bH(x,y_2),\\
 H(y,x)^q&=H(x,y),
 \end{aligned}
\]
for all $a,b\in L$ and $x,x_1,x_2,y,y_1,y_2\in W$.
Its radical and rank are defined by
\[
 \rad H=\{x\in W:H(x,y)=0\text{ for all }y\in W\},\quad
 \rank H=\dim W-\dim\rad H,
\]
where both dimensions are taken over $L$.
The Hermitian form $H$ is called nondegenerate if $\rad H=\{0\}$.
By conjugate symmetry, we have $H(x,x)^q=H(x,x)$.
It follows from \cref{lem:field}$(\mathrm{\romannumeral 3})$ that
\[
 H(x,x)\in\F_q\qquad\text{for all }x\in W.
\]
Let $\mathcal B=(w_1,\ldots,w_d)$ be an ordered $L$-basis of $W$,
where $d=\dim W$. The Gram matrix of $H$ with respect
to $\mathcal B$ is defined by
\[
 M=\bigl(H(w_i,w_j)\bigr)_{1\leq i,j\leq d}.
\]
For $x=\sum_{i=1}^d a_iw_i$ and $y=\sum_{j=1}^d b_jw_j$,
where $a_i,b_j\in L$, we have
\[
 H(x,y)=\sum_{i,j=1}^d a_i^q M_{ij}b_j.
\]
The rank of $H$ equals the rank of $M$ over $L$. In particular,
$H$ is nondegenerate if and only if $M$ is invertible.

\begin{lemma}\label{lem:adjust}
For a positive integral power $q$ of $2$ and a positive integer $m$,
regard $V=\F_{q^m}$ as an $m$-dimensional vector space over $\F_q$.
Let $f:V\to\F_q$ be a quadratic form and $U\subseteq V$ an
$\F_q$-subspace of dimension $h$. If $B_f|_U$ has rank $2k$, where $k\geq1$,
then there exists $b\in V$ such that
$f(x)+\Tr_{V/\F_q}(bx)^2=0$ for every
$x\in\rad(B_f|_U)$ and
\begin{equation}\label{eq:adjust-count}
 \#\{x\in U:f(x)+\Tr_{V/\F_q}(bx)^2=0\}
 =q^{h-1}-(q-1)q^{h-k-1}.
\end{equation}
\end{lemma}
\begin{proof}
Let $R=\rad(B_f|_U)$. Since $\dim R=h-2k$, extending a basis of
$R$ to a basis of $U$ gives a $2k$-dimensional subspace $U_0$
spanned by the added basis vectors, with $U=R\oplus U_0$.
Any $x\in U_0$ orthogonal to $U_0$ is also orthogonal to $R$,
hence to all of $U$. Thus $x\in R\cap U_0=\{0\}$, so
$B_f|_{U_0}$ is nondegenerate. We can therefore find a symplectic
basis $e_1,f_1,\ldots,e_k,f_k$ of $U_0$ for $B_f|_{U_0}$
satisfying \eqref{eq:symplectic-basis}.
For $x,y\in U$, write their unique decompositions as
\[
 x=z+\sum_{i=1}^k(u_ie_i+v_if_i),\qquad
 y=z'+\sum_{i=1}^k(u_i'e_i+v_i'f_i),
\]
where $z,z'\in R$ and $u_i,v_i,u_i',v_i'\in\F_q$.
By \eqref{eq:symplectic-basis}, vectors from distinct pairs are
orthogonal. Within each pair, we have $B_f(e_i,e_i)=B_f(f_i,f_i)=0$ and
$B_f(e_i,f_i)=B_f(f_i,e_i)=1$, since $-1=1$ in characteristic two.
Thus
\begin{align}
 B_f(x,y)&=B_f(x-z,y-z')
  =\sum_{i=1}^k B_f(u_ie_i+v_if_i,u_i'e_i+v_i'f_i)\notag\\
 &=\sum_{i=1}^k\bigl(u_iv_i'B_f(e_i,f_i)+v_iu_i'B_f(f_i,e_i)\bigr)\notag\\
 &=\sum_{i=1}^k(u_iv_i'+u_i'v_i).\label{eq:adjust-polar-coordinates}
\end{align}

By \cref{lem:field}$(\mathrm{\romannumeral 1})$, we can choose
$\mu\in\F_q$ with $\Tr_{\F_q/\F_2}(\mu)=1$.
Define $\Psi:U\to\F_q$ by
\[
 \Psi\left(z+\sum_{i=1}^k(u_ie_i+v_if_i)\right)
 =u_1^2+u_1v_1+\mu v_1^2+\sum_{i=2}^k u_iv_i,
\]
where the last sum is zero when $k=1$.
The uniqueness of the coordinates makes $\Psi$ well defined.
Also, $\Psi$ is a quadratic form and vanishes on $R$.
Indeed, for every $a\in\F_q$ and $x\in U$ as above, we have
\[
 \Psi(ax)=(au_1)^2+(au_1)(av_1)+\mu(av_1)^2
          +\sum_{i=2}^k(au_i)(av_i)=a^2\Psi(x).
\]
For $x,y\in U$, the square terms cancel in characteristic two, giving
\[
 B_\Psi(x,y)=\Psi(x+y)-\Psi(x)-\Psi(y)
            =\sum_{i=1}^k(u_iv_i'+u_i'v_i).
\]
This expression is linear in each variable, so $\Psi$ is a quadratic
form on $U$. For $x\in R$, all $u_i$ and $v_i$ are zero, hence
$\Psi(x)=0$. Comparing the formula for $B_\Psi(x,y)$ with
\eqref{eq:adjust-polar-coordinates} gives $B_\Psi(x,y)=B_f(x,y)$
for all $x,y\in U$.

Set $g=\Psi-f|_U$. Clearly, $g$ is a quadratic form on $U$ and
its polar form is zero, since
\[
 B_g(x,y)=B_\Psi(x,y)-B_f(x,y)=0\qquad(x,y\in U).
\]
Hence $g$ is the square of an $\F_q$-linear functional
$\ell:U\to\F_q$; see
\cite[discussion following Definition~2.2]{Cherlin}.
Explicitly, $\ell$ is given by $\ell(x)=g(x)^{q/2}$. The additivity of $g$ and
$g(ax)=a^2g(x)$ give
$\ell(x+y)=\ell(x)+\ell(y)$ and $\ell(ax)=a\ell(x)$
for $x,y\in U$ and $a\in\F_q$.
Extend $\ell$ to an $\F_q$-linear functional on $V$.
By \cref{lem:field}$(\mathrm{\romannumeral 1})$, there exists
$b\in V$ such that
\[
 \ell(x)=\Tr_{V/\F_q}(bx)\qquad(x\in U).
\]
Squaring this identity and using $g=\Psi-f|_U$, we obtain
\[
 f(x)+\Tr_{V/\F_q}(bx)^2=\Psi(x)\qquad(x\in U),
\]
and the quadratic form on the left vanishes on $R$.

The restriction $\Psi|_{U_0}$ is the standard quadratic form
of rank $2k$ and type $2$ in \cite[Proposition~3.8]{Li}.
Applying its zero-count formula \cite[Proposition~3.10]{Li}
gives
\[
 \#\{y\in U_0:\Psi(y)=0\}
 =q^{2k-1}-(q-1)q^{k-1}.
\]
Since $\Psi(z+y)=\Psi(y)$ for $z\in R$ and $y\in U_0$, we obtain
\[
 \#\{x\in U:\Psi(x)=0\}
 =q^{h-2k}\bigl(q^{2k-1}-(q-1)q^{k-1}\bigr)
 =q^{h-1}-(q-1)q^{h-k-1}.
\]
This proves \eqref{eq:adjust-count}.
\end{proof}

\begin{lemma}\label{lem:sections}
Let $q$ be a prime power and $B$ an alternating form of
rank $2g$ on $\F_q^m$.
For every integer $0\leq c\leq g$, there is a subspace $U$ of $\F_q^m$ such that
\[
 \rad B\subseteq U,\qquad
 \dim U=m-c,\qquad \rank(B|_U)=2g-2c.
\]
Let $H$ be a Hermitian form of rank $g$ on an $\ell$-dimensional
$\F_{q^2}$-space $E$. For every integer $0\leq c\leq\lfloor g/2\rfloor$,
there is a subspace $U$ of $E$ such that
\[
 \rad H\subseteq U,\qquad
 \dim U=\ell-c,\qquad \rank(H|_U)=g-2c.
\]
\end{lemma}
\begin{proof}
In the nondegenerate quotients $\F_q^m/\rad B$ and $E/\rad H$,
\cite[Lemmas~4.3 and~3.3]{DeBoeckVanDeVoorde} give subspaces of dimensions
$2g-c$ and $g-c$, respectively, each with a radical of dimension $c$.
Taking their inverse images gives the required subspaces.
\end{proof}

\begin{lemma}\label{lem:hermitian-count}
\textup{\cite[Lemma~2]{DumasGowSheekey}}
Let $q$ be a prime power and $H$ a Hermitian form of
rank $g$ on an $\ell$-dimensional $\F_{q^2}$-space $E$, where
$1\leq g\leq\ell$. Then we have
\begin{equation}\label{eq:hermitian-count}
 \#\{x\in E:H(x,x)=0\}
 =q^{2\ell-1}+(-1)^g(q-1)q^{2\ell-g-1}.
\end{equation}
In particular, for $g=3$ this number is
$q^{2\ell-6}(q^5-q^3+q^2)$.
\end{lemma}

\begin{lemma}\label{lem:quadratic-rank-exponents}
\textup{\cite[Eqs.~(9)--(10) and Proposition~5.2 with $i=m-g-1$]{Li}}
Let $q$ be a positive integral power of $2$, $m\geq2$ an integer,
and $K=\F_{q^m}$. For every integer $1\leq g\leq\lfloor m/2\rfloor$,
there exists a quadratic form $f_0:K\to\F_q$ whose polar form $B_{f_0}$
has rank $2g$ over $\F_q$ and which admits the representation
\begin{equation}\label{eq:quadratic-separated-exponents}
 f_0(x)=\sum_{\substack{0\leq u<v<m\\ g\leq v-u\leq m-g}}
              c_{uv}x^{q^u+q^v}\qquad(x\in K)
\end{equation}
for some coefficients $c_{uv}\in K$.
For $m\geq4$, see also~\cite[Eq.~(3.1) and Lemma~3.6$(\mathrm{\romannumeral 3})$
with $i=g$]{ZhengExact}.
\end{lemma}

\begin{lemma}\label{lem:hermitian-trace}
Let $q$ be a prime power and $\ell$ a positive integer.
Put $m=2\ell$, $K=\F_{q^m}$, and $L=\F_{q^2}$.
For every odd integer $g$ with $1\leq g\leq\ell$, there exists
a Hermitian form $H:K\times K\to L$ of rank $g$ over $L$ such that
\begin{equation}\label{eq:hermitian-diagonal-polynomial}
 H(x,x)=\sum_{\substack{0\leq u<v<m\\
                g\leq v-u\leq m-g\\
                v-u\text{ odd}}}
        c_{uv}x^{q^u+q^v}\qquad(x\in K)
\end{equation}
for some coefficients $c_{uv}\in K$.
\end{lemma}
\begin{proof}
In \cite[\S~2.2, Eqs.~(16)--(17)]{LongobardiLunardonTrombettiZhou},
take $n=\ell$ and $d=g$. For even $\ell$, take $s=\ell-1$ in (16), and for odd $\ell$, take $s=1$ in (17).
In both cases, $s$ is odd and $\gcd(s,\ell)=1$.
The resulting $\F_q$-linear code has $q^{\ell(\ell-g+1)}$ members,
and each nonzero member has
rank at least $g$. If $g<\ell$ and all nonzero members had rank at least
$g+1$, the bound in \cite[Theorem~2.4]{LongobardiLunardonTrombettiZhou}
would give at most $q^{\ell(\ell-g)}$ members. If $g=\ell$, every nonzero
member has rank $\ell$. Thus in either case we may choose a member $P$ of rank $g$.

Define $H:K\times K\to L$ by
\[
 H(x,y)=\Tr_{K/L}\bigl(yP(x)^{q^{m-s}}\bigr).
\]
Since $P$ is $L$-linear and $m-s$ is odd, $H$ is conjugate linear
in the first variable and linear in the second. Reducing the indices
of the powers of $q$ modulo $m$ in (16) and (17), we obtain
\[
 P(x)^{q^{m-s}}=\sum_{\substack{1\leq a<m\\ a\text{ odd}}}
                 b_a x^{q^a}\qquad(x\in K),
\]
where $b_a\in K$ and $b_{m-a}=b_a^{q^{m-a}}$ for each odd $a$
with $1\leq a<m$. Since $m-a$ is odd, we have
\[
 \Tr_{K/L}(yb_a x^{q^a})^q
 =\Tr_{K/L}\bigl((yb_a x^{q^a})^{q^{m-a}}\bigr)
 =\Tr_{K/L}(xb_{m-a}y^{q^{m-a}}).
\]
Summing over $a$ gives $H(x,y)^q=H(y,x)$, so $H$ is Hermitian.
By the nondegeneracy of the trace pairing in
\Cref{lem:field}$(\mathrm{\romannumeral 1})$, we have
\[
 \rad H=\{x\in K:P(x)^{q^{m-s}}=0\}=\ker P,\qquad
 \rank H=\ell-\dim\ker P=\rank P=g.
\]

For even $\ell$, the two index differences contributed by the $j$th
summand of (16) to $xP(x)^{q^{m-s}}$ satisfy
\[
 \pm s(2j-1)\equiv\ell\mp(2j-1)\pmod m
 \qquad\left(1\leq j\leq\frac{\ell-g+1}{2}\right).
\]
For odd $\ell$, (17) gives the differences $\ell$ and
$\ell\pm2j$ for $1\leq j\leq(\ell-g)/2$. In both cases every difference
is odd and lies between $g$ and $m-g$. Expanding the trace shifts both
indices by the same even integer modulo $m$. For each listed difference
$a$, ordering the shifted indices as $u<v$ gives $v-u\in\{a,m-a\}$.
Thus $v-u$ is odd and $g\leq v-u\leq m-g$, as required in
\eqref{eq:hermitian-diagonal-polynomial}.
\end{proof}

\section{Minimum distances of a family of BCH codes in characteristic two}\label{sec:quadratic-sections}

In this section, we use quadratic forms to determine the minimum distances of a family
of narrow-sense BCH codes in characteristic two. To this end, we construct a
codeword from the zeros of a quadratic form restricted to a subspace
and show that its weight attains the BCH bound.

\begin{theorem}\label{thm:quadratic-sections}
Let $q$ be a positive integral power of $2$ and $r,c,k,m$ integers
with $r\geq1$, $c\geq0$, $k\geq2$, and $m\geq2(c+k)$.
Put $Q=q^r$ and define
\begin{equation}\label{eq:quadratic-section-parameters}
 N=\frac{Q^m-1}{Q-1},\qquad
 D=\frac{Q^{m-c-1}-1}{Q-1}-Q^{m-c-k-1}.
\end{equation}
For every $\lambda\mid Q-1$, we have
\begin{equation}\label{eq:quadratic-section-distance}
 d\bigl(C_{(q,(Q^m-1)/\lambda,D,1)}\bigr)
 =\db\bigl(C_{(q,(Q^m-1)/\lambda,D,1)}\bigr)=D.
\end{equation}
\end{theorem}

The following two corollaries are applications of \Cref{thm:quadratic-sections}.

\begin{corollary}\label{cor:53}
Let $q$ be a positive integral power of $2$ and $r$ a positive integer.
Put $Q=q^r$ and, for every $\lambda\mid Q-1$, set $n=(Q^5-1)/\lambda$. Then we have
\begin{equation}\label{eq:53-main}
 d\bigl(C_{(q,n,Q^3+1,1)}\bigr)
 =\db\bigl(C_{(q,n,Q^3+1,1)}\bigr)=Q^3+Q+1.
\end{equation}
For $\lambda=1$, this proves \cref{conj:ddz} for
$(m,t)=(5r,3r)$.
\end{corollary}
\begin{proof}
Applying \cref{thm:quadratic-sections} with $(m,c,k)=(5,0,2)$,
we obtain a codeword of weight $D=Q^3+Q+1$ in $C_{(q,n,D,1)}$.
The defining set of $C_{(q,n,Q^3+1,1)}$ is
\[
 T(1,Q^3+1)
   =\bigcup_{i=1}^{Q^3}C_i.
\]
By \Cref{thm:quadratic-sections}, it suffices to prove
$T(1,Q^3+1)=T(1,D)$, since equal defining sets give equal codes.
For $1\leq h\leq Q-1$, we have
\[
 Q^2(Q^3+h)\equiv1+hQ^2\pmod{Q^5-1},
 \qquad 1+hQ^2\leq Q^3.
\]
For $h=Q$, we have
\[
 Q^4(Q^3+Q)\equiv Q^2+1\pmod{Q^5-1},
 \qquad Q^2+1\leq Q^3.
\]
These congruences also hold modulo $n$. Since $Q=q^r$, each
index $Q^3+h$, $1\leq h\leq Q$, belongs to the same
$q$-cyclotomic coset modulo $n$ as an index in
$\{1,\ldots,Q^3\}$. Its whole coset is therefore already
contained in $T(1,Q^3+1)$. Also
$n\geq(Q^5-1)/(Q-1)>D$, so \cref{lem:frobenius} gives
\[
 T(1,Q^3+1)=T(1,D),
 \qquad C_{(q,n,Q^3+1,1)}=C_{(q,n,D,1)}.
\]
Equation~\eqref{eq:53-main} now follows from \Cref{thm:quadratic-sections}.
For $\lambda=1$, it is easy to verify from \eqref{eq:bose-formula}
that the Bose distance is $Q^3+Q+1$.
\end{proof}

\begin{corollary}\label{cor:74}
Let $q$ be a positive integral power of $2$ and $r$ a positive integer.
Put $Q=q^r$ and, for every positive divisor $\lambda$ of $Q-1$, define
\[
 n=\frac{Q^7-1}{\lambda},\qquad
 D=Q^4+Q+1,\qquad W=Q^4+Q^2+Q+1.
\]
Then we have
\begin{equation}\label{eq:74-bounds}
 D\leq d\bigl(C_{(q,n,Q^4+1,1)}\bigr)\leq W
\end{equation}
and
\begin{equation}\label{eq:74-exact}
 d\bigl(C_{(q,n,W,1)}\bigr)=\db\bigl(C_{(q,n,W,1)}\bigr)=W.
\end{equation}
In particular, the ratio of the minimum distance to $D$ satisfies
\begin{equation}\label{eq:74-relative}
 1\leq\frac{d(C_{(q,n,Q^4+1,1)})}{D}<1+Q^{-2}.
\end{equation}
\end{corollary}
\begin{proof}
Applying \Cref{thm:quadratic-sections} with $(m,c,k)=(7,1,2)$,
we obtain \eqref{eq:74-exact}, since the designed distance in
\eqref{eq:quadratic-section-parameters} is $(Q^5-1)/(Q-1)-Q^3=W$.
Since $Q^4+1<W$, we have $T(1,Q^4+1)\subseteq T(1,W)$ and hence
\[
 C_{(q,n,W,1)}\subseteq C_{(q,n,Q^4+1,1)}.
\]
This inclusion and \eqref{eq:74-exact} give the upper bound in
\eqref{eq:74-bounds}.

The defining set of $C_{(q,n,Q^4+1,1)}$ is
\[
 T(1,Q^4+1)=\bigcup_{i=1}^{Q^4}C_i.
\]
For the lower bound in \eqref{eq:74-bounds}, it suffices to prove
$T(1,Q^4+1)=T(1,D)$, since equal defining sets give equal codes.
The additional indices are $Q^4+h$ with $1\leq h\leq Q$.
For $1\leq h\leq Q-1$, we have
\[
 Q^3(Q^4+h)\equiv 1+hQ^3\pmod{Q^7-1},
 \qquad 1+hQ^3\leq Q^4.
\]
For $h=Q$, we have
\[
 Q^6(Q^4+Q)\equiv Q^3+1\pmod{Q^7-1},
 \qquad Q^3+1\leq Q^4.
\]
Since $n\mid Q^7-1$ and $Q=q^r$, each $Q^4+h$ belongs to the same
$q$-cyclotomic coset modulo $n$ as an index in $\{1,\ldots,Q^4\}$.
Also $n\geq(Q^7-1)/(Q-1)>W>D$, so \cref{lem:frobenius} gives
\[
 T(1,Q^4+1)=T(1,D),\qquad C_{(q,n,Q^4+1,1)}=C_{(q,n,D,1)}.
\]
The lower bound in \eqref{eq:74-bounds} now follows from the BCH bound
in \cref{lem:bch}. Finally, since $D>Q^4$, we have
$W/D=1+Q^2/D<1+Q^{-2}$. Dividing \eqref{eq:74-bounds} by $D$ gives
\eqref{eq:74-relative}.
\end{proof}

\begin{remark}\label{rem:74-relative}
For $\lambda=1$, \eqref{eq:bose-formula} gives
\[
 \db\bigl(C_{(q,Q^7-1,Q^4+1,1)}\bigr)
 =\left\lfloor Q^4+Q+\frac{Q-2}{Q^3-1}\right\rfloor+1
 =Q^4+Q+1=D.
\]
Thus \cref{conj:ddz} with $(m,t)=(7r,4r)$ predicts that the minimum
distance is $D=q^{4r}+q^r+1$. For each fixed $q$, we have
$Q^{-2}=q^{-2r}\to0$ as $r\to\infty$, so \eqref{eq:74-relative} gives
\[
 \lim_{r\to\infty}
 \frac{d\bigl(C_{(q,q^{7r}-1,q^{4r}+1,1)}\bigr)}{q^{4r}+q^r+1}=1.
\]
\end{remark}

\subsection{Choice of the section and its support size}\label{subsec:quadratic-section-choice}

To prove \cref{thm:quadratic-sections}, put $g=c+k$ and $K=\F_{Q^m}$.
Apply \cref{lem:quadratic-rank-exponents} with $q=Q$ to choose a quadratic
form $f_0:K\to\F_Q$ as in \eqref{eq:quadratic-separated-exponents}
with $\rank(B_{f_0})=2g$. By \cref{lem:sections}, there is an
$\F_Q$-subspace $U\subseteq K$ of dimension $m-c$ such that
$\rank(B_{f_0}|_U)=2g-2c=2k$.
Choose a basis $u_1,\ldots,u_{m-c}$ of $U$ over $\F_Q$
and extend it to a basis
$u_1,\ldots,u_{m-c},v_1,\ldots,v_c$ of $K$ over $\F_Q$.
For $s_1,\ldots,s_{m-c},t_1,\ldots,t_c\in\F_Q$, define
$L_i:K\to\F_Q$ by
\[
 L_i\!\left(\sum_{j=1}^{m-c}s_ju_j+\sum_{j=1}^ct_jv_j\right)
 =t_i\qquad(1\leq i\leq c).
\]
Clearly, each $L_i$ is well defined
and $\F_Q$-linear. If $\sum_{i=1}^c\gamma_iL_i=0$ with
$\gamma_1,\ldots,\gamma_c\in\F_Q$, then evaluating this identity
at $v_j$ gives $\gamma_j=0$ for every $1\leq j\leq c$.
Hence $L_1,\ldots,L_c$ are linearly independent over $\F_Q$. Clearly, we have
\begin{equation}\label{eq:quadratic-section-kernel}
 U=\bigcap_{i=1}^c\ker L_i.
\end{equation}
By \cref{lem:field}$(\mathrm{\romannumeral 1})$, for each
$1\leq i\leq c$ there is a unique $\beta_i\in K$ such that
\[
 L_i(x)=\Tr_{K/\F_Q}(\beta_i x)=\sum_{j=0}^{m-1}\beta_i^{Q^j}x^{Q^j}\qquad(x\in K).
\]
When $c=0$, we have $U=K$ and impose no linear equations.

Apply \cref{lem:adjust} to $f_0$ and $U$, and fix $b\in K$ as in that lemma.
Define the quadratic form $f:K\to\F_Q$ by
\begin{equation}\label{eq:quadratic-section-form}
 f(x)=f_0(x)+\bigl(\Tr_{K/\F_Q}(bx)\bigr)^2.
\end{equation}
Let
\begin{equation}\label{eq:quadratic-section-zero-set}
 Z=\{x\in U:f(x)=0\}.
\end{equation}
By \eqref{eq:adjust-count}, we have
\begin{equation}\label{eq:quadratic-section-count}
 |Z|=Q^{m-c-1}-(Q-1)Q^{m-c-k-1}.
\end{equation}
For every $x\in Z\setminus\{0\}$ and $a\in\F_Q^*$, we have
\[
 ax\in U\setminus\{0\},\qquad f(ax)=a^2f(x)=0.
\]
Hence
\begin{equation}\label{eq:quadratic-section-invariance}
 a\bigl(Z\setminus\{0\}\bigr)=Z\setminus\{0\}\qquad(a\in\F_Q^*).
\end{equation}
This verifies that $Z\setminus\{0\}$ is invariant under multiplication
by $\F_Q^*$, as required in \cref{lem:indicator}.
Set
\begin{equation}\label{eq:quadratic-section-support}
 S=\{x^{Q-1}:x\in Z\setminus\{0\}\}.
\end{equation}
For every $x\in K^*$, we have
\[
 \bigl(x^{Q-1}\bigr)^N=x^{(Q-1)N}=x^{Q^m-1}=1,
\]
so $S\subseteq\mu_N$. By \cref{lem:field}$(\mathrm{\romannumeral 4})$ with $b=1$,
for $x,y\in K^*$ we have
\[
 y^{Q-1}=x^{Q-1}
 \quad\Longleftrightarrow\quad (y/x)^{Q-1}=1
 \quad\Longleftrightarrow\quad y/x\in\F_Q^*.
\]
Thus, for each $x\in Z\setminus\{0\}$, the preimages of $x^{Q-1}$
in $K^*$ are exactly the $Q-1$ elements of $\{ax:a\in\F_Q^*\}$.
By \eqref{eq:quadratic-section-invariance}, all these preimages belong
to $Z\setminus\{0\}$. Hence, for every $z\in S$, we have
\begin{equation}\label{eq:quadratic-section-fiber-size}
 \#\{y\in Z\setminus\{0\}:y^{Q-1}=z\}=Q-1.
\end{equation}
Since $0\in Z$, we have $|Z\setminus\{0\}|=|Z|-1$.
Summing \eqref{eq:quadratic-section-fiber-size} over the image $S$
defined in \eqref{eq:quadratic-section-support} gives
\[
 |Z|-1=\sum_{z\in S}\#\{y\in Z\setminus\{0\}:y^{Q-1}=z\}=(Q-1)|S|.
\]
Hence, using \eqref{eq:quadratic-section-count} and the definition
of $D$ in \eqref{eq:quadratic-section-parameters}, we obtain
\begin{equation}\label{eq:quadratic-section-size}
 |S|=\frac{|Z|-1}{Q-1}
 =\frac{Q^{m-c-1}-(Q-1)Q^{m-c-k-1}-1}{Q-1}
 =\frac{Q^{m-c-1}-1}{Q-1}-Q^{m-c-k-1}=D.
\end{equation}
It remains to verify that the size $D=|S|$ satisfies
\begin{equation}\label{eq:quadratic-section-range}
 2\leq D<N.
\end{equation}
Setting $h=m-c$ and expanding the geometric sum in
\eqref{eq:quadratic-section-size}, we obtain
\[
 D=\sum_{i=0}^{h-2}Q^i-Q^{h-k-1}.
\]
Since $h\geq 2k$ and $k\geq 2$, we have $1\leq h-k-1\leq h-3$.
Thus both $1$ and $Q^{h-2}$ remain in the sum, giving
 $D\geq 1+Q^{h-2}\geq 2$. For the upper bound, $h\leq m$ gives
$$D\leq\sum_{i=0}^{h-2}Q^i<\sum_{i=0}^{m-1}Q^i=N.$$

\subsection{The moment equations and the proof of Theorem~\ref{thm:quadratic-sections}}

By \eqref{eq:quadratic-section-size}, the set $S$ has size $D$.
To obtain a codeword of weight $D$ from $S$ using \cref{lem:support},
it remains to verify the power-sum identities \eqref{eq:moment-checks}.

\begin{lemma}\label{lem:quadratic-section-moments}
The set $S$ defined in \eqref{eq:quadratic-section-support} satisfies
\[
 \sum_{z\in S}z^j=0\qquad(1\leq j<D).
\]
\end{lemma}
\begin{proof}
Substitute \eqref{eq:quadratic-separated-exponents} with $q=Q$ and the trace expansion
$$\Tr_{K/\F_Q}(bx)=\sum_{i=0}^{m-1}b^{Q^i}x^{Q^i}$$ into
\eqref{eq:quadratic-section-form}.
Since $K=\F_{Q^m}$ has characteristic two,
for every $x\in K$ we have
\[
 f(x)=\sum_{\substack{0\leq u<v<m\\ g\leq v-u\leq m-g}}
             c_{uv}x^{Q^u+Q^v}
      +\sum_{i=0}^{m-1}b^{2Q^i}x^{2Q^i}.
\]
By \eqref{eq:quadratic-section-kernel} and \eqref{eq:quadratic-section-zero-set},
an element $x\in K$ belongs to $Z$ if and only if $f(x)=0$ and
$L_i(x)=0$ for every $1\leq i\leq c$.
Applying \eqref{eq:common-zero-indicator} to these equations with $q=Q$
and using $-1=1$ in characteristic two, we obtain the indicator polynomial
\begin{equation}\label{eq:quadratic-section-indicator}
 I(x)=\bigl(1+f(x)^{Q-1}\bigr)\prod_{i=1}^c\bigl(1+L_i(x)^{Q-1}\bigr).
\end{equation}
Expand the product in \eqref{eq:quadratic-section-indicator} as
\[
 I(x)=\sum_{e=0}^{\deg I}a_e x^e,\qquad a_e\in K.
\]
The polynomial $I(x)$ represents the indicator function of $Z\setminus\{0\}$ on $K^*$.
By \cref{lem:indicator} with $q=Q$ and $b=1$, it suffices to show that
every exponent $e$ with $a_e\ne0$ satisfies
\[
 e\not\equiv -(Q-1)j\pmod{Q^m-1}\qquad(1\leq j<D).
\]
Let $\bar e$ be the least nonnegative residue of $e$ modulo $Q^m-1$.
Writing $e=t(Q^m-1)+\bar e$ and using $x^{Q^m-1}=1$ on $K^*$, we have
\[
 x^e=(x^{Q^m-1})^t x^{\bar e}=x^{\bar e}\qquad(x\in K^*).
\]
For $1\leq j\leq D$, put $R_j=Q^m-1-(Q-1)j$. Since
$D<N=(Q^m-1)/(Q-1)$, $R_j$ is the least nonnegative residue of
$-(Q-1)j$ modulo $Q^m-1$. We compare the base-$Q$ digits of
$\bar e$ and $R_j$ for $1\leq j<D$.

The product in \eqref{eq:quadratic-section-indicator} is a sum of terms of the form
\[
 \left(f(x)^w\prod_{j\in J}L_j(x)\right)^{Q-1},
 \qquad J\subseteq\{1,\ldots,c\},\quad w\in\{0,1\}.
\]
For fixed $J$ and $w$, we first expand the product without combining
terms that have the same power of $x$. Let $e$ be the exponent of $x$
in any one of these terms.
Each monomial of $L_j$ has exponent $Q^i$ with $0\leq i<m$.
In the expansion of $f$, the exponents from $f_0$ have the form
$Q^u+Q^v$ with $0\leq u<v<m$ and $g\leq v-u\leq m-g$.
The exponents from the squared trace have the form $2Q^i=Q^i+Q^i$
with $0\leq i<m$. Write $e$ as the sum of the powers of $Q$ contributed by the
chosen monomials. For each $0\leq i<m$, let $n_i$ be the number of
times $Q^i$ occurs in this sum. Then we have
\begin{equation}\label{eq:quadratic-exponent-count}
 e=\sum_{i=0}^{m-1}n_iQ^i,\qquad
 \sum_{i=0}^{m-1}n_i=(|J|+2w)(Q-1)
 \leq(c+2)(Q-1)<m(Q-1),
\end{equation}
where the last inequality follows from $m\geq 2(c+k)$ and $k\geq2$.

Starting from $e=\sum_{i=0}^{m-1}n_iQ^i$, suppose that $n_i\geq Q$
for some $0\leq i<m-1$. Then
\[
 n_iQ^i+n_{i+1}Q^{i+1}
 =(n_i-Q)Q^i+(n_{i+1}+1)Q^{i+1}.
\]
Thus we may subtract $Q$ from the coefficient at position $i$ and
add $1$ to the coefficient at position $i+1$.
If $n_{m-1}\geq Q$, we instead use
\[
 \begin{aligned}
 e&=n_0+\sum_{i=1}^{m-2}n_iQ^i+n_{m-1}Q^{m-1}\\
  &=(n_0+1)+\sum_{i=1}^{m-2}n_iQ^i
       +(n_{m-1}-Q)Q^{m-1}+(Q^m-1)\\
  &\equiv(n_0+1)+\sum_{i=1}^{m-2}n_iQ^i
       +(n_{m-1}-Q)Q^{m-1}\pmod{Q^m-1}.
 \end{aligned}
\]
Hence we may subtract $Q$ from the coefficient at position $m-1$
and add $1$ to the coefficient at position $0$.
Each replacement decreases the sum of the coefficients by $Q-1$ and
leaves all coefficients nonnegative, so the process terminates.
Let $s$ be the number of replacements and $d_0,\ldots,d_{m-1}$
the final coefficients. Then we have
\[
 0\leq d_i<Q\qquad(0\leq i<m)
\]
and
\[
 \sum_{i=0}^{m-1}d_i=\sum_{i=0}^{m-1}n_i-s(Q-1)
 =(|J|+2w-s)(Q-1)<m(Q-1).
\]
The last inequality shows that the $d_i$ cannot all equal $Q-1$.
Consequently, the resulting integer satisfies
\[
 \sum_{i=0}^{m-1}d_iQ^i\equiv e\pmod{Q^m-1},
 \qquad
 0\leq\sum_{i=0}^{m-1}d_iQ^i
   <(Q-1)\sum_{i=0}^{m-1}Q^i=Q^m-1.
\]
It is therefore the least nonnegative residue $\bar e$, and we have
\begin{equation}\label{eq:quadratic-exponent-reduction}
 \bar e=\sum_{i=0}^{m-1}d_iQ^i,\qquad
 \sum_{i=0}^{m-1}d_i=(|J|+2w-s)(Q-1).
\end{equation}
Substituting $D$ from \eqref{eq:quadratic-section-parameters}, we obtain
\begin{align}
 R_D&=Q^m-1-(Q-1)D\notag\\
    &=Q^m-1-\bigl(Q^{m-c-1}-1-(Q-1)Q^{m-c-k-1}\bigr)\notag\\
    &=Q^m-Q^{m-c-1}+(Q-1)Q^{m-c-k-1}\notag\\
    &=(Q-1)\left(\sum_{i=m-c-1}^{m-1}Q^i+Q^{m-c-k-1}\right).
 \label{eq:quadratic-section-threshold}
\end{align}
For $1\leq j<D$, write the base-$Q$ expansion of $R_j$ as
\[
 R_j=\sum_{i=0}^{m-1}r_{j,i}Q^i,\qquad
 r_{j,i}\in\{0,1,\ldots,Q-1\}.
\]
Since $R_j-R_D=(Q-1)(D-j)>0$, \eqref{eq:quadratic-section-threshold} gives
\[
 Q^m-Q^{m-c-1}<R_D<R_j<Q^m-1.
\]
Dividing by $Q^{m-c-1}$ and taking the integer part, we obtain
\[
 \sum_{i=m-c-1}^{m-1}r_{j,i}Q^{i-(m-c-1)}
 =\left\lfloor\frac{R_j}{Q^{m-c-1}}\right\rfloor
 =Q^{c+1}-1
 =\sum_{i=0}^{c}(Q-1)Q^i.
\]
Uniqueness of the base-$Q$ expansion therefore gives
\[
 r_{j,i}=Q-1\qquad(m-c-1\leq i\leq m-1).
\]
The remaining digits satisfy
\[
 \sum_{i=0}^{m-c-2}r_{j,i}Q^i
 =R_j-(Q-1)\sum_{i=m-c-1}^{m-1}Q^i
 =R_j-\bigl(Q^m-Q^{m-c-1}\bigr)>0.
\]
Thus at least one of these nonnegative integer digits is positive,
and the digit sum of $R_j$ satisfies
\begin{equation}\label{eq:quadratic-target-digit-sum}
 \sum_{i=0}^{m-1}r_{j,i}
 =(c+1)(Q-1)+\sum_{i=0}^{m-c-2}r_{j,i}
 \geq(c+1)(Q-1)+1>(c+1)(Q-1).
\end{equation}

Suppose that $a_e\ne0$ and $\bar e=R_j$ for some $1\leq j<D$.
Different choices of monomials in the expansion of $I(x)$ can give the
same exponent $e$. Fix any choice that gives $e$. Since $\bar e=R_j$,
the digit sums in \eqref{eq:quadratic-exponent-reduction} and
\eqref{eq:quadratic-target-digit-sum} are equal, so
\[
 (|J|+2w-s)(Q-1)=\sum_{i=0}^{m-1}r_{j,i}>(c+1)(Q-1).
\]
The integer $|J|+2w-s$ is at most $c+2$, so it must equal $c+2$.
Thus every choice giving exponent $e$ uses $f$ and all $c$ linear
factors ($w=1$ and $|J|=c$), and no carries occur ($s=0$).

Since $Q=2^{\nu}$ for some positive integer $\nu$, we have
$Q-1=\sum_{t=0}^{\nu-1}2^t$ and hence
\[
 \left(f(x)\prod_{i=1}^{c}L_i(x)\right)^{Q-1}
 =\prod_{t=0}^{\nu-1}
       \left(f(x)^{2^t}\prod_{i=1}^{c}L_i(x)^{2^t}\right).
\]
Since $a_e\ne0$, some term in this expansion has exponent $e$.
Fix such a term. In characteristic two, selecting a monomial
from $f^{2^t}$ or $L_i^{2^t}$ amounts to selecting the same monomial
of $f$ or $L_i$, respectively, in $2^t$ copies of that factor
in the original expansion. Hence the preceding conclusion $s=0$
also holds for this term. Using \eqref{eq:quadratic-exponent-count},
we write its exponent as
\[
 e=\sum_{i=0}^{m-1}n_iQ^i
  =\sum_{t=0}^{\nu-1}2^t\left(\sum_{i=0}^{m-1}n_{i,t}Q^i\right),
\]
where, for $0\leq i<m$ and $0\leq t<\nu$, $n_{i,t}$ is the number
of occurrences of $Q^i$ in the exponents of the monomials selected
from $f,L_1,\ldots,L_c$ in the $t$th factor, before multiplication by $2^t$.
Thus we have
\[
 n_i=\sum_{t=0}^{\nu-1}2^t n_{i,t}\qquad(0\leq i<m)
\]
and, counting the contributions from $f,L_1,\ldots,L_c$ in each factor, we find
\begin{equation}\label{eq:quadratic-layer-total}
 \sum_{i=0}^{m-1}n_{i,t}
 =\underbrace{2}_{\text{from }f}
 +\underbrace{\sum_{\ell=1}^{c}1}_{\text{from }L_1,\ldots,L_c}
 =c+2\qquad(0\leq t<\nu).
\end{equation}
Summing the first identity over $i$ and using \eqref{eq:quadratic-layer-total},
we obtain
\[
 \sum_{i=0}^{m-1}n_i
 =\sum_{t=0}^{\nu-1}2^t\sum_{i=0}^{m-1}n_{i,t}
 =(c+2)\sum_{t=0}^{\nu-1}2^t=(c+2)(Q-1).
\]
Since $s=0$, we have $0\leq n_i<Q$ for $0\leq i<m$ and
$e=\bar e=R_j$. Thus $n_i$ and $r_{j,i}$ are the base-$Q$
digits of the same integer. Uniqueness of the base-$Q$
expansion gives $n_i=r_{j,i}$ for $0\leq i<m$.
Using the values of the top $c+1$ digits of $R_j$ established
above and $Q=2^{\nu}$, we obtain
\[
 \sum_{t=0}^{\nu-1}2^tn_{i,t}=n_i=r_{j,i}=Q-1=2^{\nu}-1
 \qquad(m-c-1\leq i\leq m-1).
\]
Reducing modulo $2$, we obtain
\begin{equation}\label{eq:quadratic-first-layer-parity}
 n_{i,0}\equiv1\pmod2,\qquad n_{i,0}\geq1
 \qquad(m-c-1\leq i\leq m-1).
\end{equation}
If any of these $c+1$ integers were at least $3$, then
\eqref{eq:quadratic-layer-total} with $t=0$ and
\eqref{eq:quadratic-first-layer-parity} would give
\[
 c+2=\sum_{i=0}^{m-1}n_{i,0}
 \geq\sum_{i=m-c-1}^{m-1}n_{i,0}
 \geq3+c,
\]
a contradiction. Hence $n_{i,0}=1$ for all $m-c-1\leq i\leq m-1$.
For $1\leq t<\nu$, suppose inductively that $n_{i,a}=1$
for all $0\leq a<t$ and $m-c-1\leq i\leq m-1$. Then
\[
 \sum_{a=t}^{\nu-1}2^{a-t}n_{i,a}
 =\frac{2^{\nu}-1-\sum_{a=0}^{t-1}2^a}{2^t}
 =\frac{2^{\nu}-1-(2^t-1)}{2^t}
 =2^{\nu-t}-1.
\]
The same parity argument and $\sum_{i=0}^{m-1}n_{i,t}=c+2$
give $n_{i,t}=1$. Thus we have
\begin{samepage}
\begin{equation}\label{eq:quadratic-layer-counts}
 n_{i,t}=1\qquad(m-c-1\leq i\leq m-1,\ 0\leq t<\nu),
\end{equation}
and
\begin{equation}\label{eq:quadratic-lower-layer-counts}
 \sum_{i=0}^{m-c-2}n_{i,t}=(c+2)-(c+1)=1\qquad(0\leq t<\nu).
\end{equation}
\end{samepage}

Fix $0\leq t<\nu$. If the selected monomial of $f$ had exponent $2Q^u$,
then one of the following two cases would occur:
\[
 m-c-1\leq u\leq m-1
 \ \Longrightarrow\ n_{u,t}\geq2,
\]
or
\[
 0\leq u\leq m-c-2
 \ \Longrightarrow\ \sum_{i=0}^{m-c-2}n_{i,t}\geq2.
\]
These two cases contradict \eqref{eq:quadratic-layer-counts} and
\eqref{eq:quadratic-lower-layer-counts}, respectively.
The selected monomial therefore has exponent $Q^u+Q^v$ with
$0\leq u<v<m$ and $g\leq v-u\leq m-g$.
If $u,v\geq m-c-1$, then
\[
 g\leq v-u\leq(m-1)-(m-c-1)=c<g,
\]
again a contradiction. If $u,v\leq m-c-2$, their two occurrences
contradict \eqref{eq:quadratic-lower-layer-counts}.
We may therefore denote these indices by $u_t,v_t$ with
\[
 0\leq u_t<m-c-1\leq v_t<m,\qquad
 u_t\leq v_t-g\leq m-1-g=m-c-k-1.
\]
By \eqref{eq:quadratic-layer-counts} and
\eqref{eq:quadratic-lower-layer-counts}, we have
\[
 \sum_{i=0}^{m-1}n_{i,t}Q^i
 =\sum_{i=m-c-1}^{m-1}Q^i+Q^{u_t}.
\]
Summing over $t$ and using \eqref{eq:quadratic-section-threshold}, we obtain
\[
 \begin{aligned}
 e&=\sum_{t=0}^{\nu-1}2^t
       \left(\sum_{i=m-c-1}^{m-1}Q^i+Q^{u_t}\right)
   =(Q-1)\sum_{i=m-c-1}^{m-1}Q^i
       +\sum_{t=0}^{\nu-1}2^tQ^{u_t}\\
  &\leq(Q-1)\sum_{i=m-c-1}^{m-1}Q^i
       +Q^{m-c-k-1}\sum_{t=0}^{\nu-1}2^t\\
  &=(Q-1)\left(\sum_{i=m-c-1}^{m-1}Q^i+Q^{m-c-k-1}\right)
   =R_D<R_j=e,
 \end{aligned}
\]
a contradiction. Thus every $e$ with $a_e\ne0$ satisfies the exponent
condition in \cref{lem:indicator}, which gives
\[
 \sum_{z\in S}z^j=0\qquad(1\leq j<D).\qedhere
\]
\end{proof}

\begin{proof}[Proof of \cref{thm:quadratic-sections}]
Put $g=c+k$ and $K=\F_{Q^m}$. Since
$1\leq g\leq\lfloor m/2\rfloor$, \cref{lem:quadratic-rank-exponents}
with $q=Q$ gives a quadratic form $f_0:K\to\F_Q$ satisfying
\eqref{eq:quadratic-separated-exponents} and $\rank(B_{f_0})=2g$.
Since $0\leq c\leq g$, \cref{lem:sections} gives an
$\F_Q$-subspace $U$ of $K$ such that
\[
 \dim U=m-c,\qquad \rank(B_{f_0}|_U)=2g-2c=2k.
\]
Applying \cref{lem:adjust} with $q=Q$ and $h=m-c\geq2k$,
we obtain $b\in K$ such that the quadratic form $f$ in
\eqref{eq:quadratic-section-form} and its zero set $Z$ in
\eqref{eq:quadratic-section-zero-set} satisfy
\eqref{eq:quadratic-section-count}.

Let $S$ be the set in \eqref{eq:quadratic-section-support}.
For every $x\in Z\setminus\{0\}$, we have
\[
 \bigl(x^{Q-1}\bigr)^N=x^{Q^m-1}=1,
\]
so $S\subseteq\mu_N$. By \eqref{eq:quadratic-section-size} and
\eqref{eq:quadratic-section-range}, we have
\[
 |S|=D,\qquad 2\leq D<N.
\]
Moreover, \cref{lem:quadratic-section-moments} gives
\[
 \sum_{z\in S}z^j=0\qquad(1\leq j<D).
\]

Let $\lambda$ be a positive divisor of $Q-1$ and put
$n=(Q^m-1)/\lambda$. Since $n\mid Q^m-1$ and $Q=q^r$, we have
\[
 \gcd(n,q)=1,\qquad
 \frac{n}{N}=\frac{Q-1}{\lambda}\in\mathbb Z_{>0},
 \qquad 2\leq D<N\leq n.
\]
The field $K=\F_{q^{rm}}$ is a finite extension of $\F_q$
containing all $n$th roots of unity, since $n\mid Q^m-1$.
In particular, it contains the primitive $n$th root used to
define $C_{(q,n,D,1)}$. Thus all hypotheses of \cref{lem:support}
hold for $S\subseteq\mu_N$ and the alphabet $\F_q$.
Since $|S|=D$, the lemma gives
\[
 d\bigl(C_{(q,n,D,1)}\bigr)
 =\db\bigl(C_{(q,n,D,1)}\bigr)=D.
\]
This proves \eqref{eq:quadratic-section-distance}.
\end{proof}

\begin{remark}\label{rem:kasami-lin-overlap}
When $q=Q=2$, the minimum-distance formula in \cref{thm:quadratic-sections}
follows from Kasami and Lin~\cite{KasamiLin} by taking $(i,j)=(k,c)$
in the notation of \cite[Lemma~2]{ZhengCharpin}. For $c=0$, the full
range of $k$ also follows from \cite[Theorem~1.2]{ZhengExact} with $i=k$.
In this case Berlekamp~\cite{Berlekamp} and
Li~\cite[Theorems~1.1(2) and~1.2]{Li} give the same distance for
$\max\{2,\lfloor m/3\rfloor\}\leq k\leq\lfloor m/2\rfloor$.
The cases
$k=\lfloor m/2\rfloor$ ($m\geq4$) and $k=\lfloor m/2\rfloor-1$ ($m\geq6$)
also occur in \cite[Theorems~11 and~15]{DingFanZhou}, respectively.
For any $Q=q^r$ in \cref{thm:quadratic-sections}, taking $(m,c,k)=(4,0,2)$
gives $D=Q^2+1$, which divides $n=(Q^4-1)/\lambda$ for every $\lambda\mid Q-1$.
Thus \cite[Theorem~7]{DDZ} gives $d=D$, and \eqref{eq:three-distances}
gives $\db=D$.
\end{remark}

\section{Minimum distances of a family of BCH codes in arbitrary characteristic}\label{sec:hermitian-sections}

In this section, we follow the approach of Section~\ref{sec:quadratic-sections}
and use Hermitian forms to determine the minimum distances of a family of
narrow-sense BCH codes in arbitrary characteristic.
Specifically, we choose a subspace on which the Hermitian form has odd rank
and construct a codeword whose weight equals the number of projective zeros
of the form on that subspace.

\begin{theorem}\label{thm:hermitian-sections}
Let $q$ be a prime power, $r\geq1$ an integer, $\rho\geq3$ an odd
integer, and $c,\ell$ integers with $c\geq0$ and $\ell\geq2c+\rho$.
Put $Q=q^r$ and define
\begin{equation}\label{eq:hermitian-section-parameters}
 N=\frac{Q^{2\ell}-1}{Q^2-1},\qquad
 D=\frac{Q^{2\ell-2c-1}-Q^{2\ell-2c-\rho}
                  +Q^{2\ell-2c-\rho-1}-1}{Q^2-1}.
\end{equation}
For every $\lambda\mid Q^2-1$, we have
\[
 d\bigl(C_{(q,(Q^{2\ell}-1)/\lambda,D,1)}\bigr)
 =\db\bigl(C_{(q,(Q^{2\ell}-1)/\lambda,D,1)}\bigr)=D.
\]
\end{theorem}

As an application of \Cref{thm:hermitian-sections} to \Cref{conj:ddz},
we obtain the following corollary.

\begin{corollary}\label{cor:85}
Let $q$ be a prime power and $r\geq1$ an integer.
Put $Q=q^r$ and, for every $\lambda\mid Q^2-1$, set $n=(Q^8-1)/\lambda$. Then we have
\begin{equation}\label{eq:85-main}
 d\bigl(C_{(q,n,Q^5+1,1)}\bigr)
 =\db\bigl(C_{(q,n,Q^5+1,1)}\bigr)=Q^5+Q^2+1.
\end{equation}
For $\lambda=1$, this proves \cref{conj:ddz} for $(m,t)=(8r,5r)$.
\end{corollary}
\begin{proof}
Applying \Cref{thm:hermitian-sections} with $(\ell,c,\rho)=(4,0,3)$,
we obtain $d(C_{(q,n,D,1)})=\db(C_{(q,n,D,1)})\allowbreak=D$,
where $D=Q^5+Q^2+1$ by \eqref{eq:hermitian-section-parameters}.

The defining set of $C_{(q,n,Q^5+1,1)}$ is
\[
 T(1,Q^5+1)=\bigcup_{i=1}^{Q^5}C_i.
\]
To prove \eqref{eq:85-main}, it suffices to show that
$T(1,Q^5+1)=T(1,D)$, since equal defining sets give equal codes.
The additional indices are $Q^5+h$ with $1\leq h\leq Q^2$.
For $1\leq h\leq Q^2-1$, we have
\[
 Q^3(Q^5+h)\equiv 1+hQ^3\pmod{Q^8-1},
 \qquad 1+hQ^3\leq Q^5.
\]
For $h=Q^2$, we have
\[
 Q^6(Q^5+Q^2)\equiv Q^3+1\pmod{Q^8-1},
 \qquad Q^3+1\leq Q^5.
\]
These congruences also hold modulo $n$, since $n\mid Q^8-1$.
As $Q=q^r$, each additional index belongs to the same $q$-cyclotomic
coset modulo $n$ as an index in $\{1,\ldots,Q^5\}$. Its entire coset
is therefore contained in $T(1,Q^5+1)$. Also
$n\geq(Q^8-1)/(Q^2-1)>D$, so \cref{lem:frobenius} gives
\[
 T(1,Q^5+1)=T(1,D),\qquad C_{(q,n,Q^5+1,1)}=C_{(q,n,D,1)}.
\]
Equation~\eqref{eq:85-main} now follows from \Cref{thm:hermitian-sections}.
For $\lambda=1$, it is easy to verify from \eqref{eq:bose-formula}
with $(m,t)=(8r,5r)$ that the Bose distance is $Q^5+Q^2+1$.
\end{proof}

\subsection{Choice of the section and its support size}

As in Section~\ref{subsec:quadratic-section-choice}, we first choose a subspace
$U$ on which the form has prescribed rank and then count its zeros on $U$
to determine the size of $S$.

Put $m=2\ell$, $g=2c+\rho$,
$K=\F_{Q^m}$, and $L=\F_{Q^2}$.
Since $g$ is odd and $g\leq\ell$, \cref{lem:hermitian-trace} with $q=Q$
gives a Hermitian form $H$ on the $L$-space $K$ of rank $g$ satisfying
\eqref{eq:hermitian-diagonal-polynomial}. By \cref{lem:sections}, there is
an $L$-subspace $U$ of $K$ such that
\[
 \dim U=\ell-c,\qquad \rank(H|_U)=g-2c=\rho.
\]
As in the construction of \eqref{eq:quadratic-section-kernel}, extend an
$L$-basis of $U$ to one of $K$. The coordinate functionals corresponding
to the $c$ added basis vectors are independent $L$-linear maps
$M_1,\ldots,M_c:K\to L$ with
\begin{equation}\label{eq:hermitian-section-kernel}
 U=\bigcap_{i=1}^c\ker M_i.
\end{equation}
By \cref{lem:field}$(\mathrm{\romannumeral 1})$,
each $M_i$ has the form $M_i(x)=\Tr_{K/L}(b_i x)$ for some $b_i\in K$.
Since $[K:L]=\ell$, we have
\begin{equation}\label{eq:hermitian-functional-expansion}
 M_i(x)=\Tr_{K/L}(b_i x)
 =\sum_{j=0}^{\ell-1}(b_i x)^{(Q^2)^j}
 =\sum_{j=0}^{\ell-1}b_i^{Q^{2j}}x^{Q^{2j}}\qquad(x\in K).
\end{equation}
When $c=0$, we have $U=K$ and impose no linear equations.

Let
\begin{equation}\label{eq:hermitian-section-zero-set}
 Z=\{x\in U:H(x,x)=0\}.
\end{equation}
Since $\rank(H|_U)=\rho$ is odd, by \eqref{eq:hermitian-count} we have
\begin{equation}\label{eq:hermitian-section-count}
 |Z|=Q^{m-2c-1}-(Q-1)Q^{m-2c-\rho-1}.
\end{equation}
For every $a\in L^*$ and $x\in Z\setminus\{0\}$, we have
\[
 ax\in U\setminus\{0\},\qquad H(ax,ax)=a^{Q+1}H(x,x)=0.
\]
Hence
\[
 a(Z\setminus\{0\})=Z\setminus\{0\}\qquad(a\in L^*).
\]
This is the invariance required in \cref{lem:indicator}. Set
\begin{equation}\label{eq:hermitian-section-support}
 S=\{x^{Q^2-1}:x\in Z\setminus\{0\}\}.
\end{equation}
For every $x\in K^*$, we have $(x^{Q^2-1})^N=x^{Q^m-1}=1$, so
$S\subseteq\mu_N$. As in the proof of \eqref{eq:quadratic-section-fiber-size},
\cref{lem:field}$(\mathrm{\romannumeral 4})$ with $b=2$ gives
\[
 y^{Q^2-1}=x^{Q^2-1}\quad\Longleftrightarrow\quad y/x\in L^*
 \qquad(x,y\in K^*).
\]
For each $x\in Z\setminus\{0\}$, the preimages of $x^{Q^2-1}$ are therefore
the $Q^2-1$ elements of $xL^*$, all of which lie in $Z\setminus\{0\}$.
Counting these preimages gives $|Z|-1=(Q^2-1)|S|$. By
\eqref{eq:hermitian-section-count} and \eqref{eq:hermitian-section-parameters},
we obtain
\begin{equation}\label{eq:hermitian-section-size}
 |S|=\frac{|Z|-1}{Q^2-1}
 =\frac{Q^{m-2c-1}-(Q-1)Q^{m-2c-\rho-1}-1}{Q^2-1}=D.
\end{equation}

It remains to verify that the size $D=|S|$ satisfies
\begin{equation}\label{eq:hermitian-section-range}
 2\leq D<N.
\end{equation}
Since $\ell-c\geq\rho\geq3$, we have $m-2c-\rho-1\geq\rho-1\geq2$.
By \eqref{eq:hermitian-section-count}, we obtain
\[
 Q^2<Q^{m-2c-\rho-1}(Q^\rho-Q+1)=|Z|<Q^m.
\]
It follows from \eqref{eq:hermitian-section-size} that the integer
$D$ is greater than $1$ and less than $(Q^m-1)/(Q^2-1)=N$.

\subsection{The moment equations and the proof of Theorem~\ref{thm:hermitian-sections}}

By \eqref{eq:hermitian-section-size}, the set $S$ has size $D$.
To apply \cref{lem:support}, we now verify the power-sum identities
\eqref{eq:moment-checks} for this set.

\begin{lemma}\label{lem:hermitian-section-moments}
The set $S$ defined in \eqref{eq:hermitian-section-support} satisfies
\[
 \sum_{z\in S}z^j=0\qquad(1\leq j<D).
\]
\end{lemma}

\begin{proof}
Let $F(x)\in K[x]$ be the polynomial in \eqref{eq:hermitian-diagonal-polynomial}
with $q=Q$, so that $F(x)=H(x,x)\in\F_Q$ for $x\in K$.
By \eqref{eq:hermitian-section-kernel} and \eqref{eq:hermitian-section-zero-set},
an element $x\in K$ belongs to $Z$ if and only if $F(x)=0$ and $M_i(x)=0$ for $1\leq i\leq c$.
Applying \eqref{eq:common-zero-indicator} over $\F_Q$ for $F$ and over
$\F_{Q^2}$ for the $M_i$, we obtain the indicator polynomial
\begin{equation}\label{eq:hermitian-section-indicator}
 I(x)=\bigl(1-F(x)^{Q-1}\bigr)\prod_{i=1}^c\bigl(1-M_i(x)^{Q^2-1}\bigr)
     =\sum_{e=0}^{\deg I}a_e x^e.
\end{equation}
This polynomial represents the indicator function of $Z\setminus\{0\}$ on $K^*$.
By \cref{lem:indicator} with $q=Q$ and $b=2$, it suffices to show that
every exponent $e$ with $a_e\ne0$ satisfies
\[
 e\not\equiv-(Q^2-1)j\pmod{Q^m-1}\qquad(1\leq j<D).
\]
Let $\bar e$ be the least nonnegative residue of $e$ modulo $Q^m-1$.
For $1\leq j\leq D$, put $R_j=Q^m-1-(Q^2-1)j$.
Since $D<N=(Q^m-1)/(Q^2-1)$ by \eqref{eq:hermitian-section-range},
$R_j$ is the least nonnegative residue of $-(Q^2-1)j$ modulo $Q^m-1$.
We compare the base-$Q$ digits of $\bar e$ and $R_j$ for $1\leq j<D$.

To count the powers of $Q$ in an exponent, write
$M_i(x)^{Q^2-1}=\bigl(M_i(x)M_i(x)^Q\bigr)^{Q-1}$.
By \eqref{eq:hermitian-functional-expansion}, we have
\[
 M_i(x)M_i(x)^Q
 =\left(\sum_{u=0}^{\ell-1}(b_i x)^{Q^{2u}}\right)
  \left(\sum_{v=0}^{\ell-1}(b_i x)^{Q^{2v+1}}\right)
 =\sum_{u,v=0}^{\ell-1}(b_i x)^{Q^{2u}+Q^{2v+1}}.
\]
The product in \eqref{eq:hermitian-section-indicator} is a sum of terms
\[
 (-1)^{|J|+w}\left(F(x)^w\prod_{j\in J}
  \bigl(M_j(x)M_j(x)^Q\bigr)\right)^{Q-1},
 \qquad J\subseteq\{1,\ldots,c\},\quad w\in\{0,1\}.
\]
Fix $J$ and $w$, put $k=|J|+w$, and expand the product before
collecting like powers of $x$. Each of the $Q-1$ copies contributes
one monomial from each of its $k$ factors. A monomial from
$M_j(x)M_j(x)^Q$ has exponent $Q^{2u}+Q^{2v+1}$ with
$0\leq u,v<\ell$. By \eqref{eq:hermitian-diagonal-polynomial},
a monomial from $F(x)$ has exponent $Q^u+Q^v$, where
$0\leq u<v<m$, $g\leq v-u\leq m-g$, and $v-u$ is odd.
Thus each of the $k(Q-1)$ selected monomials contributes two powers
of $Q$ to the exponent $e$ of their product.
For $0\leq i<m$, let $n_i$ count the occurrences of $Q^i$ in this sum.
Then we have
\[
 e=\sum_{i=0}^{m-1}n_i Q^i
\]
and
\[
 \sum_{i=0}^{m-1}n_i=2k(Q-1)\leq2(c+1)(Q-1)<m(Q-1),
\]
since $m=2\ell$ and $\ell\geq2c+\rho$ with $\rho\geq3$.
As in the derivation of \eqref{eq:quadratic-exponent-reduction}, each
cyclic carry decreases the sum of the coefficients by $Q-1$.
If $s$ carries are made, the base-$Q$ digits $d_i$ of $\bar e$ satisfy
\[
 \bar e=\sum_{i=0}^{m-1}d_iQ^i,\qquad
 \sum_{i=0}^{m-1}d_i=2k(Q-1)-s(Q-1)=(2k-s)(Q-1).
\]

Put $T=\{m-2c-1,\ldots,m-1\}$. Substituting $D$ from
\eqref{eq:hermitian-section-parameters} and using $g=2c+\rho$, we obtain
\begin{align}
 R_D&=Q^m-1-(Q^2-1)D\notag\\
    &=Q^m-Q^{m-2c-1}+(Q-1)Q^{m-g-1}\notag\\
    &=(Q-1)\left(\sum_{i\in T}Q^i+Q^{m-g-1}\right).
 \label{eq:hermitian-section-threshold}
\end{align}
Fix $1\leq j<D$ and write $R_j=\sum_{i=0}^{m-1}r_iQ^i$ in base $Q$.
Since $R_j-R_D=(Q^2-1)(D-j)>0$, we have
\[
 (Q-1)\sum_{i\in T}Q^i=Q^m-Q^{m-2c-1}<R_D<R_j<Q^m-1.
\]
Thus $r_i=Q-1$ for every $i\in T$ and at least one lower digit is positive.
It follows that
\[
 \sum_{i=0}^{m-1}r_i=(2c+1)(Q-1)+\sum_{i=0}^{m-2c-2}r_i
 >(2c+1)(Q-1).
\]

Suppose that $a_e\ne0$ and $\bar e=R_j$. Fix any choice of monomials
in the expansion of $I(x)$ whose product has exponent $e$.
Since $\bar e=R_j$, their base-$Q$ digit sums are equal, so
\[
 (2c+1)(Q-1)<\sum_{i=0}^{m-1}r_i=(2k-s)(Q-1)\leq 2(c+1)(Q-1).
\]
The integer $2k-s$ must therefore equal $2(c+1)$.
Since $k\leq c+1$ and $s\geq0$, every such choice has $k=c+1$ and $s=0$.
Thus all $c+1$ nonconstant summands are used, and $n_i=r_i$ for
$0\leq i<m$ with $e=\bar e=R_j$.

The two indices of a monomial of $F$ differ by at least $g=2c+\rho$.
Since two indices in $T$ differ by at most $2c$, at most one index of
each such monomial lies in $T$. Counting all occurrences in $T$ gives
\[
 (2c+1)(Q-1)=\sum_{i\in T}n_i
 \leq\underbrace{Q-1}_{F^{Q-1}}
    +\sum_{j=1}^{c}\underbrace{2(Q-1)}_{M_j^{Q^2-1}}
 =(2c+1)(Q-1).
\]
Equality forces both indices of each monomial selected from $M_j(x)M_j(x)^Q$
to lie in $T$. Each of the $Q-1$ monomials selected from $F$ has one
index $v_t\in T$ and one lower index $u_t$ satisfying
\[
 0\leq u_t\leq v_t-g\leq m-g-1\qquad(1\leq t\leq Q-1).
\]
Hence \eqref{eq:hermitian-section-threshold} gives
\[
 e=(Q-1)\sum_{i\in T}Q^i+\sum_{t=1}^{Q-1}Q^{u_t}
 \leq(Q-1)\left(\sum_{i\in T}Q^i+Q^{m-g-1}\right)=R_D<R_j=e,
\]
a contradiction. The exponent condition of \cref{lem:indicator}
therefore holds, and we obtain
\[
 \sum_{z\in S}z^j=0\qquad(1\leq j<D).\qedhere
\]
\end{proof}

\begin{proof}[Proof of \cref{thm:hermitian-sections}]
Put $m=2\ell$ and $g=2c+\rho$. Since $g$ is odd, $g\leq\ell$, and
$0\leq c\leq\lfloor g/2\rfloor$, \cref{lem:hermitian-trace,lem:sections}
give the form $H$ and the subspace $U$ with $\rank(H|_U)=\rho$.
The set $S\subseteq\mu_N$ in \eqref{eq:hermitian-section-support} has
size $D$ by \eqref{eq:hermitian-section-size}, and
\cref{lem:hermitian-section-moments} gives
\[
 \sum_{z\in S}z^j=0\qquad(1\leq j<D).
\]

For every positive divisor $\lambda$ of $Q^2-1$, put $n=(Q^m-1)/\lambda$.
Since $n\mid Q^m-1$ and $Q=q^r$, we have $\gcd(n,q)=1$, and the field
$K=\F_{Q^m}$ contains all $n$th roots of unity. By the definition of $N$
and \eqref{eq:hermitian-section-range}, we also have
\[
 \frac{n}{N}=\frac{Q^2-1}{\lambda}\in\mathbb Z_{>0},\qquad
 2\leq D<N\leq n.
\]
Applying \cref{lem:support} to $S$ now gives
\[
 d\bigl(C_{(q,n,D,1)}\bigr)=\db\bigl(C_{(q,n,D,1)}\bigr)=D.\qedhere
\]
\end{proof}

\begin{remark}\label{rem:hermitian-overlap}
For $q=Q=2$ and $(\ell,c,\lambda)=(5,0,3)$, \cref{thm:hermitian-sections}
shows that the lower bounds $149$ and $165$ of Zhang, Liu, and Xie~\cite[Theorem~18
and Example~21 of the preprint]{ZhangLiuXie} are the exact minimum distances
of the length-$341$ codes for $\rho=3$ and $\rho=5$, respectively.
The same theorem gives $d=\db=37$ for $C_{(2,255,37,1)}$, which lies outside
the explicit families in \cite[Theorems~6--9]{ZhengGoodZeroSets},
\cite[Theorem~1.2]{Li}, and \cite[Theorem~5 of the preprint]{Sun}.
For general $Q=q^r$ and $(\ell,c,\rho)=(3,0,3)$, the designed distance $D=Q^3+1$ divides
$n=(Q^6-1)/\lambda$ precisely when $\lambda\mid Q-1$. For these lengths,
\cite[Theorem~7]{DDZ} and \eqref{eq:three-distances} give $d=\db=D$.
The primitive case $\lambda=1$ also follows from \cite[Theorem~8]{CCDLGoppa}
with $(m,t)=(6r,3r)$.
\end{remark}

\section{A smaller designed distance for BCH codes of projective length}\label{sec:hermitian-design}

In this section, we consider the case $c=0$ of \Cref{thm:hermitian-sections}
at the projective length $N=(Q^{2\ell}-1)/(Q^2-1)$. By comparing
$q$-cyclotomic cosets modulo $N$, we show that lowering the designed
distance from $D$ to $D-Q-1$ leaves the defining set unchanged.
Thus the gap between the Bose distance and the specified designed distance
can be arbitrarily large for each fixed $q$.

\begin{theorem}\label{thm:hermitian-design}
Let $q$ be a prime power, $Q$ a positive integral power of $q$,
$\ell\geq4$ an integer, and $\rho$ an odd integer with $3\leq\rho\leq\ell$. Define
\begin{equation}\label{eq:hermitian-design-parameters}
 N=\frac{Q^{2\ell}-1}{Q^2-1},\qquad
 D=\frac{Q^{2\ell-1}-Q^{2\ell-\rho}+Q^{2\ell-\rho-1}-1}{Q^2-1},
 \qquad \Delta=D-Q-1.
\end{equation}
Then we have
\[
 C_{(q,N,\Delta,1)}=C_{(q,N,D,1)}
\]
and
\begin{equation}\label{eq:hermitian-design-distance}
 d\bigl(C_{(q,N,\Delta,1)}\bigr)=\db\bigl(C_{(q,N,\Delta,1)}\bigr)=D.
\end{equation}
For every $\lambda\mid Q^2-1$, put $n=(Q^{2\ell}-1)/\lambda$. Then we have
\[
 d\bigl(C_{(q,n,D,1)}\bigr)=\db\bigl(C_{(q,n,D,1)}\bigr)=D.
\]
In particular, setting $\rho=3$ in \eqref{eq:hermitian-design-parameters} gives
\[
 D=Q^{2\ell-3}+\frac{Q^{2\ell-4}-1}{Q^2-1}.
\]
If we also take $\lambda=1$, then the primitive code with designed distance
$Q^{2\ell-3}+1$ satisfies
\begin{equation}\label{eq:hermitian-primitive-bounds}
 \left\lfloor\frac{Q^{2\ell}-2}{Q^3-1}\right\rfloor+1
 \leq d\bigl(C_{(q,Q^{2\ell}-1,Q^{2\ell-3}+1,1)}\bigr)\leq D.
\end{equation}
\end{theorem}

\begin{proof}
Putting $m=2\ell$ and applying \Cref{thm:hermitian-sections}
with $c=0$, we obtain
\[
 d\bigl(C_{(q,n,D,1)}\bigr)=\db\bigl(C_{(q,n,D,1)}\bigr)=D
 \qquad\bigl(n=(Q^m-1)/\lambda,\ \lambda\mid Q^2-1\bigr).
\]
Taking $\lambda=Q^2-1$ gives $n=N$. The defining set of $C_{(q,N,\Delta,1)}$ is
\[
 T(1,\Delta)=\bigcup_{i=1}^{\Delta-1}C_i,
\]
where $C_i$ denotes the $q$-cyclotomic coset of $i$ modulo $N$. To prove
\eqref{eq:hermitian-design-distance}, it suffices to show that
$T(1,\Delta)=T(1,D)$ at length $N$, since equal defining sets give equal codes.
The additional indices are $D-h$ for $1\leq h\leq Q+1$.
For $1\leq h\leq Q$, we multiply $D-h$ by $Q^{m-2}$ modulo $N$.
For $h=Q+1$, we have $D-h=\Delta$ and use $Q^{m-1}$ instead.
In each case we show that the resulting residue lies in $\{1,\ldots,\Delta-1\}$.

To compute these residues, we first expand $D$ using
\eqref{eq:hermitian-design-parameters}. Since $Q^m\equiv1\pmod N$, we have
\begin{align}
 Q^{m-2}D
 &=Q^{m-2}\left(Q^{m-\rho}\frac{(Q^2)^{(\rho-1)/2}-1}{Q^2-1}
      +\frac{(Q^2)^{(m-\rho-1)/2}-1}{Q^2-1}\right)\notag\\
 &=Q^{m-2}\left(\sum_{i=0}^{(\rho-3)/2}Q^{m-\rho+2i}
      +\sum_{i=0}^{(m-\rho-3)/2}Q^{2i}\right)\notag\\
 &\equiv \sum_{i=0}^{(\rho-3)/2}Q^{m-\rho+2i-2}
        +Q^{m-2}+\sum_{i=1}^{(m-\rho-3)/2}Q^{2i-2}\pmod N\notag\\
 &\equiv D+\bigl(Q^{m-\rho-2}-Q^{m-3}\bigr)
          +\bigl(Q^{m-2}-Q^{m-\rho-3}\bigr)\pmod N\notag\\
 &\equiv D-Q^{m-3}+(Q-1)Q^{m-\rho-3}+Q^{m-2}\pmod N.
 \label{eq:hermitian-closure-shift}
\end{align}
The first sum in the expansion of $D$ contains $Q^{m-3}$, and the
second contains $1$. The two sums use distinct powers of $Q$, all at
most $Q^{m-3}$, so we obtain
\[
 Q^{m-3}+1\leq D\leq\sum_{i=0}^{m-3}Q^i<Q^{m-2}<N.
\]
As $m\geq8$ and $Q\geq2$, it follows that $2\leq\Delta<D<N$.

Put $M=(Q^{m-2}-1)/(Q^2-1)$. Then $N=Q^{m-2}+M$, and hence
\[
 Q^{m-2}\equiv-M\pmod N,\qquad Q^2M=N-1\equiv-1\pmod N.
\]
By \eqref{eq:hermitian-closure-shift}, for $1\leq h\leq Q+1$ we have
\begin{equation}\label{eq:hermitian-closure-representatives}
 Q^{m-2}(D-h)\equiv R_h\pmod N,\qquad
 R_h=D-Q^{m-3}+(Q-1)Q^{m-\rho-3}+(h-1)M.
\end{equation}

First, let $1\leq h\leq Q$. Since $D>Q^{m-3}$, we have $R_h>0$.
Using $h-1\leq Q-1$, $\rho\geq3$, and the definition of $M$, we obtain
\begin{align}
 \Delta-R_h
 &=Q^{m-3}-(Q-1)Q^{m-\rho-3}-(h-1)M-Q-1\notag\\
 &\geq\bigl(Q^{m-3}-(Q-1)M\bigr)-(Q-1)Q^{m-6}-Q-1\notag\\
 &=\frac{Q^{m-3}+1}{Q+1}-(Q-1)Q^{m-6}-Q-1\notag\\
 &>Q^{m-6}-Q-1\notag\\
 &\geq Q^2-Q-1>0.
 \label{eq:hermitian-closure-first-bound}
\end{align}
Here we used $Q^3/(Q+1)>Q$ for $Q\geq2$ and $m\geq8$.
Thus $1\leq R_h<\Delta$.

Now let $h=Q+1$. Multiplying \eqref{eq:hermitian-closure-representatives}
by $Q$ and using $Q^2M\equiv-1\pmod N$, we obtain
\begin{equation}\label{eq:hermitian-closure-last}
 Q^{m-1}\Delta\equiv R\pmod N,\qquad
 R=Q(D-Q^{m-3})+(Q-1)Q^{m-\rho-2}-1.
\end{equation}
Since $D-Q^{m-3}\geq1$, we have $R>0$. To show that $R<\Delta$, we use
the bound for $R_Q$ from the first case. By the definitions of $D$ and $M$, we have
\[
 QM-D=\frac{Q^{m-\rho-1}-1}{Q+1}>0.
\]
Substituting $h=Q$ in \eqref{eq:hermitian-closure-representatives} and
using \eqref{eq:hermitian-closure-last}, we obtain
\[
 \Delta-R=Q(\Delta-R_Q)+(Q-1)(QM-D)+Q^2>0,
\]
where $\Delta-R_Q>0$ by \eqref{eq:hermitian-closure-first-bound}.

Since $N\mid Q^m-1$, we have $\gcd(N,q)=1$. As $Q$ is a power of $q$, the congruences
\eqref{eq:hermitian-closure-representatives} and
\eqref{eq:hermitian-closure-last} place every additional index $D-h$ in
the same $q$-cyclotomic coset modulo $N$ as an index in
$\{1,\ldots,\Delta-1\}$. By \cref{lem:frobenius}, we have
\[
 T(1,\Delta)=T(1,D),\qquad C_{(q,N,\Delta,1)}=C_{(q,N,D,1)}.
\]
Equation~\eqref{eq:hermitian-design-distance} now follows from
\Cref{thm:hermitian-sections}.

Finally, take $\rho=3$ and $\lambda=1$, so that $n=Q^{2\ell}-1$.
By \eqref{eq:hermitian-design-parameters}, we have
\[
 D=Q^{2\ell-3}+\frac{Q^{2\ell-4}-1}{Q^2-1}>Q^{2\ell-3}+1.
\]
Thus $T(1,Q^{2\ell-3}+1)\subseteq T(1,D)$, which gives
$C_{(q,n,D,1)}\subseteq C_{(q,n,Q^{2\ell-3}+1,1)}$. Since $d(C_{(q,n,D,1)})=D$,
this inclusion gives the upper bound in
\eqref{eq:hermitian-primitive-bounds}. For the lower bound, write $Q=q^r$.
Applying \eqref{eq:bose-formula} with extension degree $2r\ell$ and
exponent $r(2\ell-3)$, we obtain
\[
 \db\bigl(C_{(q,n,Q^{2\ell-3}+1,1)}\bigr)
 =\left\lfloor\frac{Q^{2\ell}-2}{Q^3-1}\right\rfloor+1.
\]
The lower bound follows from \eqref{eq:three-distances}.
\end{proof}

\section*{Acknowledgment}

This work was supported in part by the National Natural Science
Foundation of China under Grant 62427802 and in part by the Basic
Research Program of Jiangsu under Grant BK20253031.

\end{document}